\documentclass[11pt, a4paper]{article}

\usepackage[utf8]{inputenc}
\usepackage[T1]{fontenc}
\usepackage{lmodern}
\usepackage{microtype}

\usepackage[left=2.0cm, right=2.0cm, top=2.0cm, bottom=2.0cm, headheight=22pt]{geometry}
\usepackage{setspace}
\usepackage{parskip}
\usepackage{fancyhdr}
\usepackage{titlesec}
\usepackage{enumitem}
\usepackage{placeins}

\usepackage{amsmath}
\usepackage{amssymb}

\usepackage{graphicx}
\usepackage{booktabs}
\usepackage{tabularx}
\usepackage{array}
\usepackage{float}
\usepackage{caption}
\usepackage{xcolor}

\usepackage{natbib}

\usepackage{xurl}
\usepackage{hyperref}

\definecolor{accentnavy}{HTML}{1B365D}
\definecolor{boxborder}{HTML}{2B5B84}
\definecolor{boxbg}{HTML}{F4F7FA}
\definecolor{mutedgray}{HTML}{5A6577}

\hypersetup{
    colorlinks=true,
    linkcolor=boxborder,
    citecolor=boxborder,
    urlcolor=boxborder,
    pdfencoding=auto,
    pdftitle={The Regressive Drag: Quantifying the Economic Cost and Distributional Impact of Blanket 20 mph Regimes and LTNs in London},
    pdfauthor={Stylianos Kampakis},
    pdfsubject={Economic Appraisal and Distributional Incidence of Blanket 20 mph Limits and LTNs in Greater London},
    pdfkeywords={20 mph speed limits, Low Traffic Neighbourhoods, London transport economics, bus speeds, distributional equity, benefit-cost appraisal}
}

\setlist{itemsep=2.0pt, parsep=0pt, topsep=2.5pt}

\titleformat{\section}{\large\bfseries\color{accentnavy}}{\thesection}{0.65em}{}
\titleformat{\subsection}{\normalsize\bfseries\color{accentnavy}}{\thesubsection}{0.55em}{}
\titlespacing*{\section}{0pt}{10pt plus 2pt minus 2pt}{3.5pt plus 1pt}
\titlespacing*{\subsection}{0pt}{7.5pt plus 2pt minus 1.5pt}{2.5pt plus 1pt}

\renewcommand{\headrulewidth}{0.4pt}
\renewcommand{\headrule}{\hbox to\headwidth{\color{boxborder!35}\leaders\hrule height \headrulewidth\hfill}}

\newcommand{\tablenote}[1]{%
    \par\vspace{0.3em}%
    \begin{minipage}{\textwidth}\footnotesize #1\end{minipage}%
}

\graphicspath{{figures/}}

\title{\vspace{-1.3cm}%
    {\fontsize{17}{21}\selectfont\bfseries\color{accentnavy} The Regressive Drag:\\[0.18em]
    Quantifying the Economic Cost and Distributional Impact\\[0.12em]
    of Blanket 20\,mph Regimes and LTNs in London}\\[0.45em]
    {\normalsize\color{mutedgray} An Official UK Government Appraisal of Road Delay, Bus Slowdowns, and Household Burden}
}
\author{%
    \textbf{Stylianos Kampakis, PhD, CStat}\thanks{Independent Research. Chartered Statistician (Royal Statistical Society) and Founder, The Tesseract Academy. Correspondence: \texttt{stylianos.kampakis@gmail.com}. Companion safety study: \citet{Kampakis2026} (\url{https://arxiv.org/abs/2609.37266}).}\\[0.25em]
    {\small\textit{Chartered Statistician \quad|\quad Founder, The Tesseract Academy \quad|\quad Working Paper, December 2026}}
}
\date{\vspace{-0.75cm}}

\begin{document}
\maketitle
\thispagestyle{plain}

\vspace{0.15em}
\noindent{\small\textbf{\color{accentnavy}Abstract}}
\vspace{-0.15em}

\begin{quote}\small\setlength{\parskip}{4pt}
London has placed blanket 20\,mph limits on over half its roads and now proposes tying 70\% of borough road-safety grants to a 25\% coverage quota. Yet policy debate focuses almost entirely on safety aspirations while leaving recurring economic costs uncounted.

Using official UK government appraisal values, traffic counts, and 14~years of bus records across all 33 boroughs, three findings emerge. First, blanket 20\,mph limits cost London \pounds 1.0~billion to \pounds 5.9~billion a year in lost time and fuel, with commercial vans, lorries, and buses bearing over half of main-road losses. Second, bus speeds have hit a 14-year low of 9.11\,mph, costing \pounds 56.7~million a year per 0.25\,mph drop just to maintain frequencies. Third, lower-paid working-class boroughs pay 1.9 times the income share of affluent inner London.

Ten-year benefit-cost simulations reveal an Enforcement Paradox: stricter cameras on main roads destroy far more value than they save in crashes. Targeted residential calming and school-hours crossing engineering pass government value-for-money rules; blanket main-road quotas do not.
\end{quote}

\noindent{\footnotesize\textbf{\color{accentnavy}Keywords:} 20\,mph speed limits, Low Traffic Neighbourhoods, London transport economics, bus speeds, distributional equity, benefit-cost appraisal}

\vspace{0.45em}

\noindent\setlength{\fboxsep}{7.5pt}\setlength{\fboxrule}{0.8pt}%
\fcolorbox{boxborder}{boxbg}{%
\begin{minipage}{\dimexpr\textwidth-2\fboxsep-2\fboxrule\relax}
\footnotesize
\textbf{\small\color{accentnavy}Key Findings at a Glance}
\begin{itemize}[leftmargin=1.15em, itemsep=2.6pt, topsep=3.5pt]
    \item \textbf{A regressive bill on working Londoners:} Under moderate 8\% speed compliance (2026 prices), a self-employed tradesperson loses \pounds 1,258 a year, a delivery courier loses \pounds 2,461, and a taxi or private-hire driver loses \pounds 3,270. An inner-London professional who works from home and rides the Tube pays \pounds 0. Across London's 32 residential boroughs, the lowest-earning fifth pays \textbf{1.91 times} the income share of the highest-earning fifth.
    \item \textbf{\pounds 1.0~billion to \pounds 5.9~billion in annual city-wide drag:} Excluding trunk motorways, blanket 20\,mph limits cost Greater London \pounds 1.04~billion a year in 2026 money (\pounds 934~million in official 2023 appraisal prices) even at minimal 3\% sign-only slowdowns. Costs climb to \pounds 2.91~billion under 8\% partial compliance and \pounds 5.88~billion under 15\% camera enforcement, with commercial vans, lorries, and buses bearing \textbf{52.5\%} of main-road time losses.
    \item \textbf{Slower buses and a hidden subsidy hole:} Every single London borough (33 of 33) ran slower buses in 2025/26 than a decade earlier, hitting a 14-year network low of \textbf{9.11\,mph} in 2026/27. Every 0.25\,mph further slowdown forces Transport for London to fund \textbf{252 extra buses} costing \textbf{\pounds 56.7~million a year} just to preserve current frequencies.
    \item \textbf{Targeted engineering beats blanket quotas:} In 10,000 ten-year simulations, blanket main-road 20\,mph limits return just \textbf{7 to 10 pence} of safety benefit per pound of cost, failing break-even 99.8\% to 100\% of the time. By contrast, physically calmed residential zones (\textbf{\pounds 1.02} per pound) and school-hours 20\,mph with crossing upgrades (\textbf{\pounds 1.55} per pound) pass government value-for-money rules.
\end{itemize}
\end{minipage}%
}

\clearpage

\section{Introduction: The Missing Half of London's \texorpdfstring{20\,mph}{20 mph} Debate}\label{sec:intro}

Over the past decade, speed management in London has undergone a quiet revolution. What began as targeted traffic calming on residential side streets has expanded into blanket statutory 20\,mph speed limits across more than half of the capital's road network. Nearly 100\% of council-managed streets in central and inner London now carry a 20\,mph sign, alongside more than 140\,km of Transport for London (TfL) arterial Red Routes converted between 2020 and 2024.

In December 2026, TfL proposed taking that expansion much further. Under its draft funding rules, up to 70\% of boroughs' Safer Corridors road-safety grants (Local Implementation Plan funding) would depend on councils committing to place at least 25\% of borough-managed roads at 20\,mph within three years. Because inner-London boroughs already stand at 94\% to 100\% coverage, this funding penalty lands squarely on outer-London councils that have chosen to keep 30\,mph on main routes, including Bromley (4.9\% coverage), Hillingdon (8.0\%), Bexley (9.6\%), Havering (9.9\%), Barnet (10.0\%), and Redbridge (23.0\%).

Yet London's public debate over blanket 20\,mph limits and Low Traffic Neighbourhoods (LTNs) suffers from a glaring blind spot. Supporters frame these policies almost solely around road-safety aspirations, routinely assuming that sign-only limits on wide main roads will copy the casualty drops once seen in physically calmed residential side streets \citep{Grundy2009}. Critics complain about slower deliveries, longer commutes, and delayed buses, but rarely put rigorous UK Treasury numbers on those costs.

\subsection{What the Crash Evidence Already Shows}
In our companion safety study of 111,462 official London injury crashes between 2020 and 2024 \citep{Kampakis2026}, we audited the safety half of the balance sheet. Across 14 distinct road environments, no road type showed a statistically reliable reduction in fatal and serious crash shares on 20\,mph roads compared with 30\,mph roads. Instead, four busy movement settings recorded higher severe-crash shares under 20\,mph limits: main A-roads (up 1.78 percentage points), junctions (up 0.82 percentage points), pedestrian crossings (up 1.48 percentage points), and single carriageways (up 0.85 percentage points).

The same study audited London's Low Traffic Neighbourhoods after correcting for a well-known statistical trap called regression to the mean, where streets chosen after an unusual spike in crashes naturally drift back down on their own. Naive before-and-after counts overstated apparent inside-zone crash drops by three to ten times. Once that rebound was removed, only one of four evaluated LTNs retained a statistically reliable inside-zone safety improvement.

These London findings align closely with national British evidence. Transport engineers have long separated physically calmed \emph{20\,mph zones} (residential side streets fitted with humps, raised tables, and narrowed entries) from \emph{sign-only 20\,mph limits} on open roads. \citet{Grundy2009} found a 41.9\% drop in casualties across 399 physically calmed residential zones in London between 1986 and 2006, and Edinburgh achieved safety gains through a combined engineering approach \citep{Kokka2024}. By contrast, the UK government's own guidance cautions that sign-only limits only work where traffic already travels close to 20\,mph \citep{DfT2013}. In its landmark national evaluation of 12 English sign-only schemes, the Department for Transport found median speed reductions of just 0.7\,mph on residential streets and 0.9\,mph on main corridors, adding 3\% to 5\% to journey times with insufficient evidence of significant crash reductions \citep{DfT2018Headline, DfT2018Technical}. Recent long-term UK studies confirm that sign-only schemes deliver much weaker safety results than physical traffic calming \citep{Quddus2025, Hunter2023}.

\subsection{The Warning From Wales and the Purpose of This Study}
The hidden economic bill of blanket statutory limits first came into national view when Wales cut its default restricted-road limit from 30\,mph to 20\,mph in September 2023. Remarkably, the Welsh Government's own pre-rollout impact assessment warned that lost travel time would outweigh all safety, health, active-travel, and environmental gains by more than three to one, imposing roughly \pounds 4.5~billion in journey-time costs over 30 years for a return of just 33 pence per pound \citep{WelshRIA2022}. Official monitoring later confirmed that main-road speeds fell by an average of 2.8\,mph and journey times rose on 57 of 60 tracked routes \citep{TfW2025}. Sustained public opposition \citep{YouGov2024} forced ministers to launch an exceptions review returning hundreds of arterial road sections back to 30\,mph \citep{WelshExceptions2024}.

London faces an even steeper trade-off than Wales. The capital concentrates roughly three times Wales's population, vastly denser commercial van and bus volumes per kilometre, and 1.76~billion annual bus trips onto a tightly packed urban road grid. Yet London has converted half its roads and 140\,km of Red Routes without publishing a comparable city-wide government economic appraisal.

This working paper supplies that missing economic ledger. Importantly, this study does \emph{not} argue against lower speeds everywhere. Physically calmed residential side streets and peak-hour school streets make strong engineering and economic sense where children walk and through-traffic is minimal. The mistake is imposing blanket statutory limits across working London's main arteries, bus corridors, and outer-London distributor roads without counting who pays.

The remainder of this paper is written in plain English for policymakers, journalists, and citizens, with every equation, statistical model, and borough-by-borough table preserved in the Technical Appendix. Section~\ref{sec:method} explains how we calculated the costs using official UK government figures. Section~\ref{sec:whopays} opens with the human impact on everyday workers and London's 32 residential boroughs. Section~\ref{sec:citywide} presents the city-wide economic bill and 14 years of official London bus slowdowns. Section~\ref{sec:paradox} explains the Enforcement Paradox and compares blanket quotas against targeted engineering in 10,000 ten-year simulations. Section~\ref{sec:policy} sets out four practical reforms for London.

\section{How We Measured the Cost (In Plain English)}\label{sec:method}

To keep this appraisal beyond partisan dispute, every single traffic count, hourly time value, fuel curve, crash cost, bus budget, and wage figure comes directly from official UK government, Transport for London, and Office for National Statistics datasets retrieved in December 2026. Our method rests on four straightforward steps, with all formal equations and dataset codes documented in Appendices~\ref{app:data} through~\ref{app:mc}.

\paragraph{1. Using the government's own price tags.}
When the UK Treasury and Department for Transport evaluate any new railway, bypass, or road scheme, they assign official monetary values to every minute of working time, commuting time, leisure travel, fuel burned, vehicle wear, and crash prevented \citep{DfTTAG2026}. We take those exact December 2026 official government road-appraisal values off the shelf. Because government appraisal books state statutory figures in 2023 prices, we report everyday 2026 sterling equivalents alongside official 2023 appraisal totals using the Treasury's official inflation adjustment (1.1095). To stay strictly conservative, we apply the lower urban business-car hourly rate (\pounds 15.61 per hour) rather than the much higher national average (\pounds 27.54 per hour), and we run a strict sensitivity check that cuts heavy lorry time values by nearly three-quarters down to driver wages alone.

\paragraph{2. Counting urban roads only, with zero motorways.}
Official 2024 government road-traffic accounts show London's urban streets carry \textbf{28.76~billion vehicle-kilometres} of motor traffic every year \citep{DfTCGN2026}. We split that mileage cleanly into \textbf{15.81~billion vehicle-kilometres} on locally managed main A-roads (across 1,803 counted road links spanning 1,753\,km) and \textbf{12.95~billion vehicle-kilometres} on minor borough roads. All 2.51~billion vehicle-kilometres on trunk motorways and national trunk A-roads are completely excluded so highway traffic never inflates urban totals. Bus mileage is capped strictly to London's official operated bus-kilometres so no bus route is double-counted.

\paragraph{3. Separating three realistic speed-drop scenarios.}
Speed limits only change journey times to the extent that traffic actually slows down. Moreover, baseline speeds vary hugely across London, from 6.9\,mph in the congested City of London to 24.4\,mph on outer roads in Havering. Rather than picking one arbitrary guess, we start from each borough's actual observed 2024 road and bus speeds and test three real-world compliance benchmarks:
\begin{itemize}
    \item \textbf{Scenario 1: Sign-Only Reality (3\% slower).} Matches both the UK government's 2018 sign-only study and our own statistical tracking of London's main roads and buses, where signs without cameras reduce average speeds by roughly 2\% to 3.3\%.
    \item \textbf{Scenario 2: Partial Compliance (8\% slower).} Matches real-world main-road monitoring after Wales's default 20\,mph rollout (equal to roughly 1.2 to 2.0\,mph slower on outer-London main roads).
    \item \textbf{Scenario 3: Strict Camera Enforcement (15\% slower).} Represents active average-speed cameras pushing traffic on former 30\,mph arteries close to full 20\,mph compliance.
\end{itemize}
Two physical rules govern the arithmetic. First, losing speed on an already slow urban road hurts disproportionately: dropping from 15\,mph to 13\,mph adds far more lost minutes per mile than dropping from 30\,mph to 28\,mph. Second, modern petrol, diesel, and hybrid vehicles burn slightly more energy per kilometre when forced below 30\,mph in stop-start urban traffic, as captured by the government's own speed-fuel curves. For London buses, we apply a 25\% dampening cushion because time spent stopped at bus shelters boarding passengers does not depend on the posted speed limit.

\paragraph{4. Cross-checking against real road tracking (and catching a 2025 GPS data glitch).}
Alongside our bottom-up cost model, we audited six years of official government main-road GPS speed records across all 33 boroughs (2019 to 2024) and 14 financial years of official London bus speed tracking covering 5,841 borough-periods from 2013/14 through 2026/27 \citep{TfLBus2026}. During this audit, we discovered a critical official data break: in April 2025, the Department for Transport switched its underlying GPS probe sample, causing an artificial overnight jump in reported main-road speeds across \textbf{all 33 London boroughs} (averaging +1.25\,mph, with an artificial delay drop of 28.5 seconds per mile). Any naive comparison stitching 2024 and 2025 together would falsely claim London traffic suddenly sped up. Our main road-speed tests therefore stick strictly to consistent 2019 to 2024 records, with the April 2025 break audited separately in Appendix~\ref{app:panel}.

\section{Who Pays? A Regressive Tax on Working-Class Londoners}\label{sec:whopays}

City-wide billions can easily feel abstract. To see how slower urban roads land on real household budgets, it helps to start with the everyday Londoners who actually have to move across the city for a living.

\subsection{Six Everyday London Workers}
Table~\ref{tab:personas} translates official UK government travel-time and vehicle-operating costs into annual hours lost and 2026 pounds spent across six representative London workers. The contrast could hardly be sharper.

\begin{table}[htbp]
    \centering
    \caption{Annual Personal Cost of Blanket 20\,mph Slowdowns Across Six Everyday London Workers (2026 Money, Combining Lost Time, Extra Fuel, and Vehicle Wear).}
    \label{tab:personas}
    \small
    \resizebox{\textwidth}{!}{%
    \begin{tabular}{@{}lrrrrrrr@{}}
        \toprule
        \textbf{Everyday Worker Profile} & \textbf{Annual} & \multicolumn{2}{c}{\textbf{Sign-Only ($-3\%$)}} & \multicolumn{2}{c}{\textbf{Partial ($-8\%$)}} & \multicolumn{2}{c}{\textbf{Cameras ($-15\%$)}} \\
        \cmidrule(lr){3-4} \cmidrule(lr){5-6} \cmidrule(lr){7-8}
        & \textbf{Urban km} & \textbf{Hours} & \textbf{2026\pounds} & \textbf{Hours} & \textbf{2026\pounds\ (\% pay)} & \textbf{Hours} & \textbf{2026\pounds\ (\% pay)} \\
        \midrule
        Licensed Taxi / Private-Hire Driver (75 mi/day) & 28,968 & 48.4 & \pounds 1,163 & 136.1 & \pounds 3,270 (9.1\%) & 276.2 & \pounds 6,631 (18.4\%) \\
        Multi-Drop Delivery Van Driver (55 mi/day) & 22,128 & 28.4 & \pounds 876 & 79.7 & \pounds 2,461 (7.0\%) & 161.8 & \pounds 4,989 (14.3\%) \\
        Self-Employed Tradesperson (van, 32 mi/day) & 12,360 & 15.3 & \pounds 448 & 43.1 & \pounds 1,258 (3.0\%) & 87.4 & \pounds 2,550 (6.1\%) \\
        Home Care Worker (car, 24 mi/day, 8 visits) & 9,270 & 11.9 & \pounds 241 & 33.4 & \pounds 678 (2.5\%) & 67.8 & \pounds 1,374 (5.0\%) \\
        Outer-London Bus Commuter (7 mi/day) & 2,591 & 3.6 & \pounds 61 & 9.9 & \pounds 170 (0.4\%) & 19.6 & \pounds 337 (0.9\%) \\
        Inner-London WFH / Tube Professional (0 mi) & 0 & 0.0 & \pounds 0 & 0.0 & \pounds 0 (0.0\%) & 0.0 & \pounds 0 (0.0\%) \\
        \bottomrule
    \end{tabular}%
    }
    \tablenote{\textit{Notes:} Calculated using DfT TAG Data Book v2.04 values of time, fuel curves (\texttt{A1.3.12}), and non-fuel operating costs (\texttt{A1.3.14}), expressed in 2026 sterling via the official TAG GDP deflator (1.1095). Percentage of pay compares annual personal drag against typical London gross earnings for each occupation (e.g., \pounds 27,500 for domiciliary care workers).}
\end{table}

Under moderate 8\% speed compliance, a self-employed plumber, electrician, or builder driving 32 urban miles a day in a service van loses \textbf{43.1 working hours} and \textbf{\pounds 1,258 every year}, equal to 3.0\% of typical skilled-trades pay. If average-speed cameras enforce a 15\% slowdown, that bill doubles to \textbf{\pounds 2,550 a year} and more than two full working weeks spent sitting in traffic.

For Londoners who drive full time, the squeeze is even harsher. A multi-drop courier van driver loses \textbf{\pounds 2,461 a year} (7.0\% of earnings) under 8\% compliance, climbing to \textbf{\pounds 4,989} under camera enforcement. A licensed black-cab or private-hire driver covering 75 urban miles a day loses \textbf{\pounds 3,270 a year} (9.1\% of pay) at 8\% compliance and \textbf{\pounds 6,631} at 15\%. Even a domiciliary care worker driving between eight home visits a day loses \textbf{\pounds 678 a year} out of a \pounds 27,500 salary at 8\% compliance, rising to \textbf{\pounds 1,374} (5.0\% of pay) under strict cameras.

Compare those bills with an affluent inner-London knowledge worker who works from home three days a week and takes the Underground twice a week. Their annual personal road drag is exactly \textbf{0.0 hours and \pounds 0}.

\subsection{A Clear Class Divide Across London's 32 Residential Boroughs}
Scaling up from individual workers to all 32 residential London boroughs confirms that blanket speed limits act as a sharp regressive tax. (We exclude the City of London from resident-burden tests because only 5,346 workers live inside the Square Mile alongside over 600,000 daytime commuters.)

\begin{figure}[htbp]
    \centering
    \includegraphics[width=0.89\textwidth]{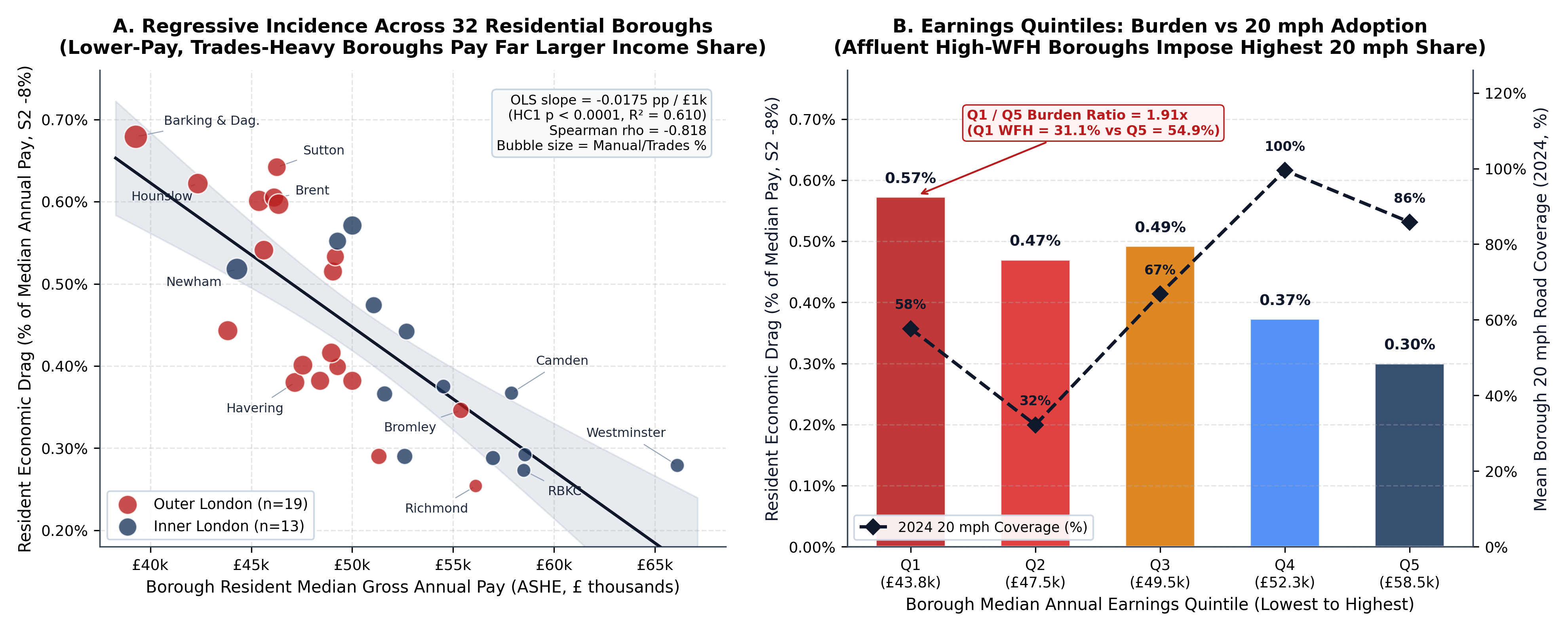}
    \caption{\textbf{Blanket 20\,mph limits hit London's lowest-paid working-class boroughs nearly twice as hard as affluent inner-London enclaves.} Panel~A plots each residential borough's resident road burden (share of median annual pay under 8\% compliance) against official median resident earnings, with larger circles marking higher trades, care, and manual workforce shares. Panel~B compares earnings quintiles from lowest (Q1) to highest (Q5) against actual 2024 borough 20\,mph road coverage, exposing a 1.91-to-1 regressive burden alongside opposite policy adoption.}
    \label{fig:regressivity}
\end{figure}

Figure~\ref{fig:regressivity} pairs official resident median earnings \citep{ONSASHE2026} with each borough's Census 2021 commuting modes and skilled-trades, care, and operative workforce shares \citep{ONSCensus2021}. Residents living in the lowest-earning fifth of London boroughs bear \textbf{1.91 times} the proportional income burden of residents in the highest-earning fifth: 0.57\% of median annual earnings versus 0.30\%. In that lowest-paid quintile, median earnings average \pounds 43,844, nearly two in five residents (38.7\%) work in trades, care, or manual occupations, and only 31.1\% can work from home. In the highest-paid quintile, median pay averages \pounds 58,505, over half of residents (54.9\%) work from home, and fewer than one in five (18.9\%) hold manual or care jobs.

Looking at individual boroughs makes the inequality impossible to miss. Barking and Dagenham has London's lowest resident median pay (\pounds 39,281), nearly half its workforce in manual, trades, or care roles (48.5\%), and just 20.7\% working from home; its residents carry a burden equal to 0.68\% of median income. That is \textbf{2.7 times} the proportional burden borne by wealthy Richmond upon Thames (median pay \pounds 56,121, 58.8\% working from home, 0.25\% burden) and \textbf{2.4 times} that of Westminster (0.28\%). Across all 32 residential boroughs, resident burden falls steeply as pay, home-working, and Tube/rail station access rise, and increases significantly with manual workforce share and 2025 neighbourhood deprivation \citep{IoD2025}. Full statistical regression tables are presented in Appendix~\ref{app:regressivity}.

\subsection{Where Traffic Slows Versus Who Actually Pays}
\begin{figure}[htbp]
    \centering
    \includegraphics[width=0.89\textwidth]{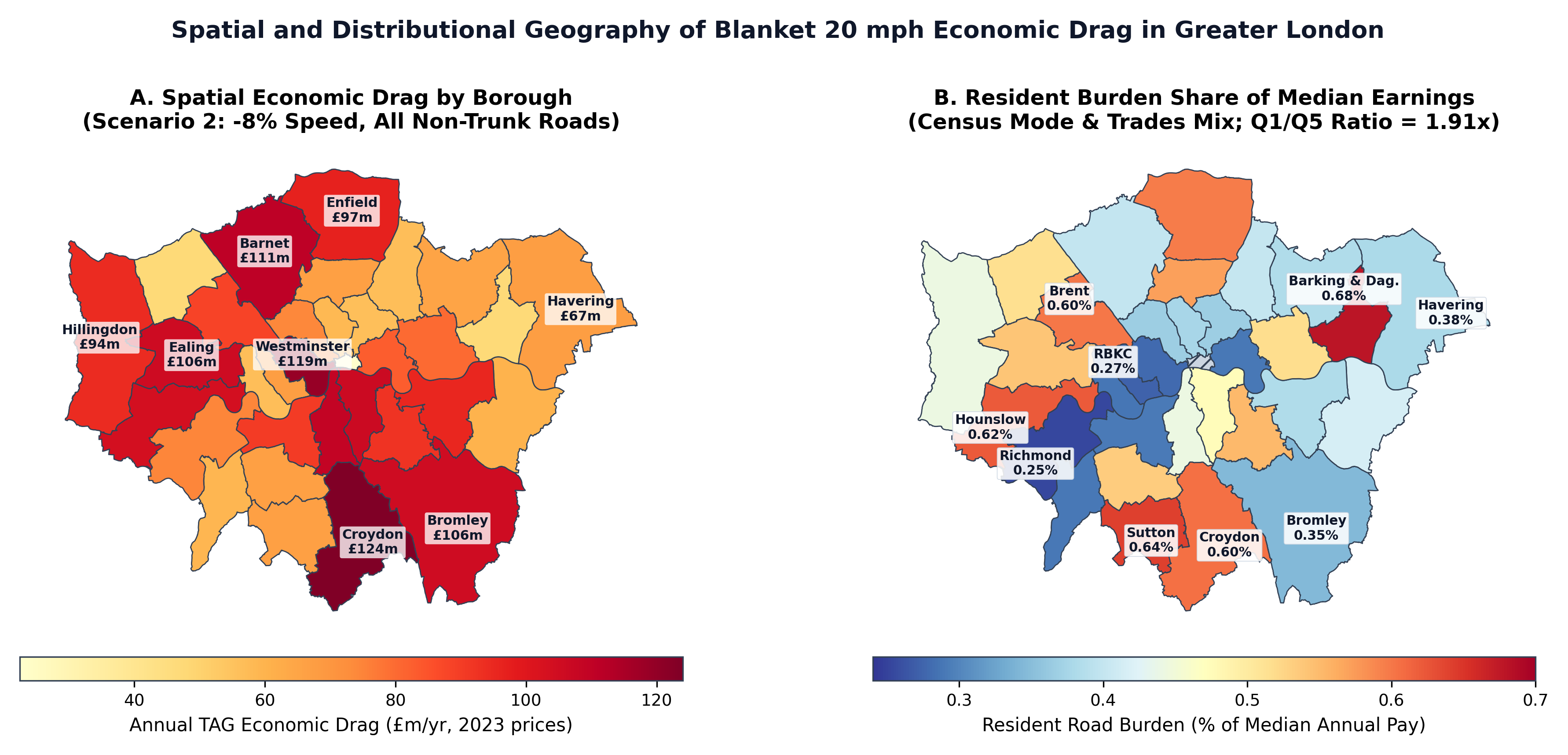}
    \caption{\textbf{Central London generates heavy pass-through commercial delay, but working-class outer boroughs bear the steepest personal income hit.} Panel~A maps total annual economic drag occurring inside each borough under 8\% compliance (2023 appraisal prices). Panel~B isolates the personal road burden borne by local residents as a percentage of borough median annual pay across 32 residential boroughs (City of London hatched due to its tiny resident base of 5,346 workers).}
    \label{fig:map}
\end{figure}

Figure~\ref{fig:map} highlights a subtle distinction that official consultations almost always miss. Panel~A maps where road delay physically happens across London under 8\% compliance. High-volume outer boroughs absorb huge annual bills, led by Croydon (\pounds 123.9m), Barnet (\pounds 110.5m), Ealing (\pounds 105.9m), Bromley (\pounds 105.7m), and Hounslow (\pounds 104.0m). Yet wealthy central hubs such as Westminster (\pounds 119.1m), Lambeth (\pounds 109.0m), and Southwark (\pounds 106.5m) also glow bright red on Panel~A because millions of commercial vans, buses, and outer-London commuters pass through them every day.

Once we separate pass-through traffic from local residents in Panel~B, central London flips deep blue (low resident burden) while outer working-class boroughs glow dark red. Measuring only where congestion occurs inside borough boundaries hides this class divide completely, yielding zero correlation with local resident earnings (Appendix~\ref{app:regressivity}).

\subsection{The Political Geography of Who Imposes \texorpdfstring{20\,mph}{20 mph}}
Panel~B of Figure~\ref{fig:regressivity} also reveals a striking political inversion. Which London councils raced to place nearly 100\% of their streets under 20\,mph limits by 2024 \citep{HealthyStreets2024}? Overwhelmingly, they are affluent, rail-saturated, work-from-home boroughs such as Westminster, Kensington and Chelsea, Richmond, Camden, Hammersmith and Fulham, and Islington. Across London's 32 residential boroughs, 2024 borough 20\,mph coverage rises sharply with work-from-home rates and Underground/rail station density, and drops sharply wherever residents depend on vans, cars, or buses to get to work.

Inner London enjoys an average of \textbf{0.82 rapid-transit stations per square kilometre}, and only 20.8\% of its workers commute by road. Outer London averages just \textbf{0.17 stations per square kilometre} (nearly five times fewer rail options) and almost double the road-commuting rate at 39.4\%. Using TfL's 70\% road-safety grant condition to force a 25\% blanket 20\,mph quota onto outer boroughs therefore exports a policy designed by transit-rich, home-working enclaves onto working-class commuters who have no Underground alternative.

\section{The City-Wide Bill: \texorpdfstring{\pounds 1\,bn to \pounds 5.9\,bn}{£1bn to £5.9bn} a Year and Slower Buses}\label{sec:citywide}

Adding up every lost minute and extra drop of fuel across London's 28.76~billion urban vehicle-kilometres reveals an economic drag far larger than public debate acknowledges.

\subsection{Billions Lost Every Year, Half Borne by Working Vehicles and Buses}
\begin{figure}[htbp]
    \centering
    \includegraphics[width=0.89\textwidth]{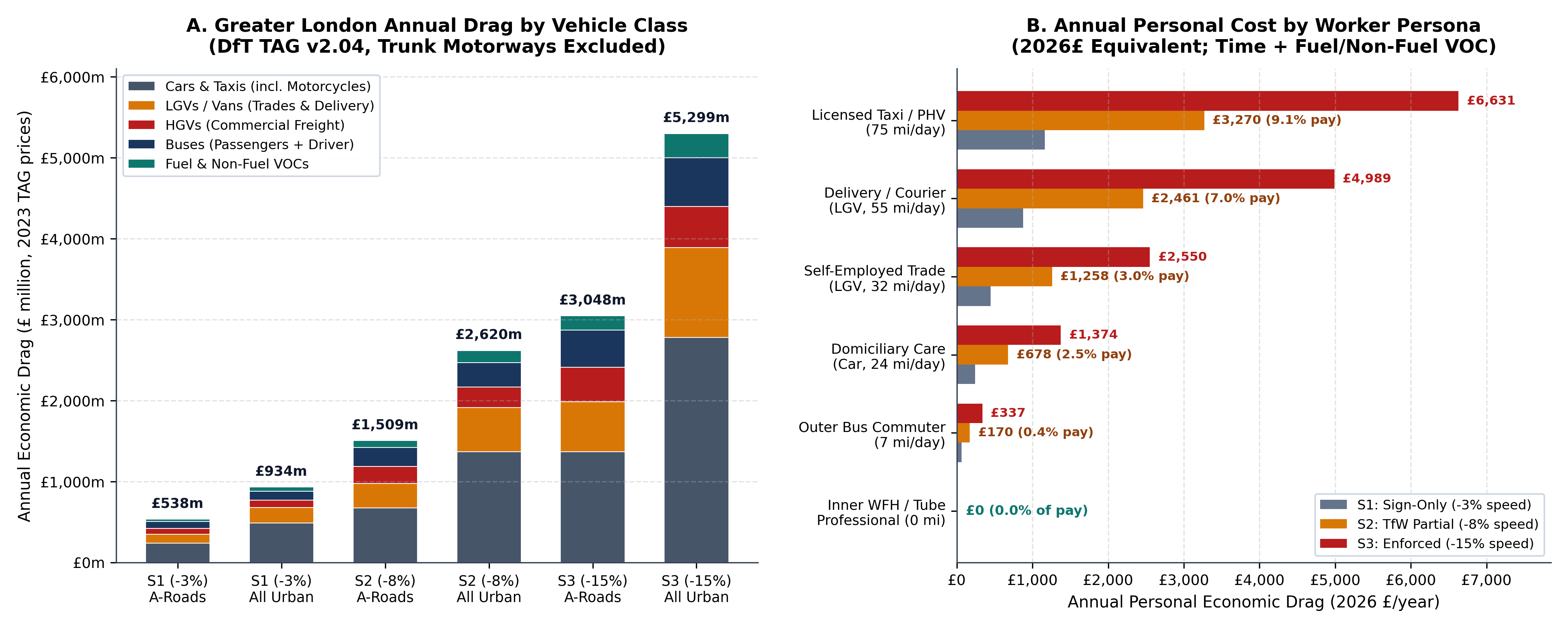}
    \caption{\textbf{Blanket 20\,mph limits impose up to \pounds 5.3~billion a year in official appraisal drag (\pounds 5.9~billion in 2026 money), hitting commercial fleets and working drivers hardest.} Panel~A breaks down annual Greater London drag across main A-roads and all non-motorway urban roads by vehicle type (2023 statutory appraisal prices). Panel~B compares annual personal time and operating bills in 2026 sterling across six everyday London workers.}
    \label{fig:cost_breakdown}
\end{figure}

Table~\ref{tab:city_summary} summarises Greater London's annual economic drag under all three compliance scenarios, presented in both everyday 2026 sterling and statutory 2023 UK government appraisal prices. Figure~\ref{fig:cost_breakdown} displays the breakdown by vehicle type alongside the six everyday worker bills.

\begin{table}[htbp]
    \centering
    \caption{Annual Greater London Economic Drag by Compliance Scenario and Road Type (2026 Everyday Sterling and Official 2023 Government Appraisal Prices, Excluding Motorways).}
    \label{tab:city_summary}
    \small
    \resizebox{\textwidth}{!}{%
    \begin{tabular}{@{}llrrrrrrr@{}}
        \toprule
        \textbf{Speed-Drop} & \textbf{Road Scope} & \textbf{Total} & \textbf{Total} & \textbf{Cars \&} & \textbf{Vans} & \textbf{Lorries} & \textbf{Buses} & \textbf{Fuel \&} \\
        \textbf{Scenario} & & \textbf{(2026\pounds m)} & \textbf{(2023\pounds m)} & \textbf{Taxis} & \textbf{(2023\pounds m)} & \textbf{(2023\pounds m)} & \textbf{(2023\pounds m)} & \textbf{Wear} \\
        \midrule
        Sign-Only & Main A-Roads & \textbf{597.0} & 538.1 & 231.2 & 108.4 & 74.3 & 83.8 & 31.8 \\
        ($-3.0\%$ speed) & \textbf{All Urban Roads} & \textbf{1,036.3} & \textbf{934.1} & 470.7 & 194.0 & 88.8 & 110.1 & 53.5 \\
        \midrule
        Partial Compliance & Main A-Roads & \textbf{1,673.7} & 1,508.6 & 650.1 & 304.8 & 208.9 & 232.3 & 88.1 \\
        ($-8.0\%$ speed) & \textbf{All Urban Roads} & \textbf{2,907.1} & \textbf{2,620.3} & 1,323.4 & 545.6 & 249.7 & 305.3 & 148.7 \\
        \midrule
        Camera-Enforced & Main A-Roads & \textbf{3,381.9} & 3,048.2 & 1,319.3 & 618.5 & 424.0 & 461.4 & 175.5 \\
        ($-15.0\%$ speed) & \textbf{All Urban Roads} & \textbf{5,878.9} & \textbf{5,298.9} & 2,685.8 & 1,107.2 & 506.8 & 606.4 & 296.3 \\
        \bottomrule
    \end{tabular}%
    }
    \tablenote{\textit{Notes:} Trunk motorways (\texttt{TM}) and trunk A-roads (\texttt{TA}) excluded. Vehicle-class breakdown columns are in statutory 2023 DfT TAG market prices; motorcycles are included in Totals (\pounds 8.6m on A-roads and \pounds 17.0m across all urban roads under Sign-Only). Minor roads alone and the driver-wage-only lorry sensitivity test are detailed in Appendix Table~\ref{tab:drag_full}.}
\end{table}

Even under the smallest realistic sign-only slowdown (3\% slower), London's main A-roads lose \textbf{\pounds 597~million a year} in 2026 money (\pounds 538.1~million in official 2023 appraisal prices). Across all non-motorway urban roads, that minimal sign-only bill reaches \textbf{\pounds 1.04~billion a year} (\pounds 934.1~million in 2023 prices), equal to \textbf{41.2~million lost vehicle-hours} every single year.

At 8\% partial compliance (matching Wales's real-world monitoring), the annual bill climbs to \textbf{\pounds 1.67~billion} on main A-roads (\pounds 1.51~billion in 2023 prices) and \textbf{\pounds 2.91~billion} across all urban roads (\pounds 2.62~billion in 2023 prices). Under strict 15\% camera enforcement, main A-road losses hit \textbf{\pounds 3.38~billion} and total city-wide urban losses reach \textbf{\pounds 5.88~billion a year} (\pounds 5.30~billion in 2023 prices).

Three features of this bill stand out for London's economy:
\begin{enumerate}
    \item \textbf{Working vehicles and public transport carry over half the main-road burden.} Under 8\% compliance on main A-roads, commercial vans (\pounds 304.8m), heavy lorries (\pounds 208.9m), and buses (\pounds 232.3m) absorb \textbf{\pounds 746.0~million a year}, or \textbf{52.5\%} of all monetised A-road time loss before even counting business car journeys and licensed taxis.
    \item \textbf{The results do not depend on lorry valuation assumptions.} Because the latest UK appraisal book increased official heavy-lorry time values to account for logistics capital \citep{ArupFreight2023}, we re-ran the entire city-wide model valuing lorries at driver wages alone. Total city-wide drag fell by just \textbf{7.0\%} (from \pounds 2.62~billion to \pounds 2.44~billion in 2023 prices under 8\% compliance; Appendix Table~\ref{tab:drag_full}).
    \item \textbf{Outer London faces a steep new bill under TfL's quota.} Across the 13 outer and mixed boroughs with under 65\% 20\,mph coverage in 2024 that are directly targeted by TfL's proposed 25\% funding condition, annual economic drag spans \textbf{\pounds 365.8~million} under sign-only slowdowns to \textbf{\pounds 1.03~billion} under partial compliance and \textbf{\pounds 2.08~billion} under camera enforcement (2023 prices).
\end{enumerate}

\subsection{What Real-World Speed Tracking Shows on London Roads}
Do London's real-world speed records confirm that blanket 20\,mph limits actually slow traffic down? Looking strictly at consistent pre-2025 government GPS tracking on local A-roads (before the April 2025 data-provider change described in Section~\ref{sec:method}), a clear gap emerges between policy groups.

Ten boroughs that switched rapidly into blanket 20\,mph coverage between 2019 and 2024 (lifting average coverage from 42.4\% to 94.0\%, including Westminster, Kensington and Chelsea, Richmond, Merton, Kingston, and Hounslow) saw main-road speeds drop by \textbf{4.1\%} (0.51\,mph slower, with delay up 6.3 seconds per mile). Eleven already-blanket inner boroughs that absorbed TfL's 140\,km Red Route 20\,mph rollout slowed by \textbf{5.2\%} (0.61\,mph slower, with delay up 17.4 seconds per mile). By contrast, the nine outer-London control boroughs that avoided blanket limits saw speeds dip by only \textbf{1.4\%} (0.27\,mph).

Controlling for permanent borough differences and city-wide yearly shifts, a full borough 20\,mph rollout is linked to a statistically significant \textbf{3.3\% drop in main-road speed} (Appendix Table~\ref{tab:panel_did}). That empirical slowdown sits right on top of our conservative Scenario~1 benchmark, confirming that sign-only orders genuinely slow urban traffic even when compliance stays partial.

\subsection{Fourteen Years of Slower Buses and a Hidden TfL Subsidy Hole}
\begin{figure}[htbp]
    \centering
    \includegraphics[width=0.89\textwidth]{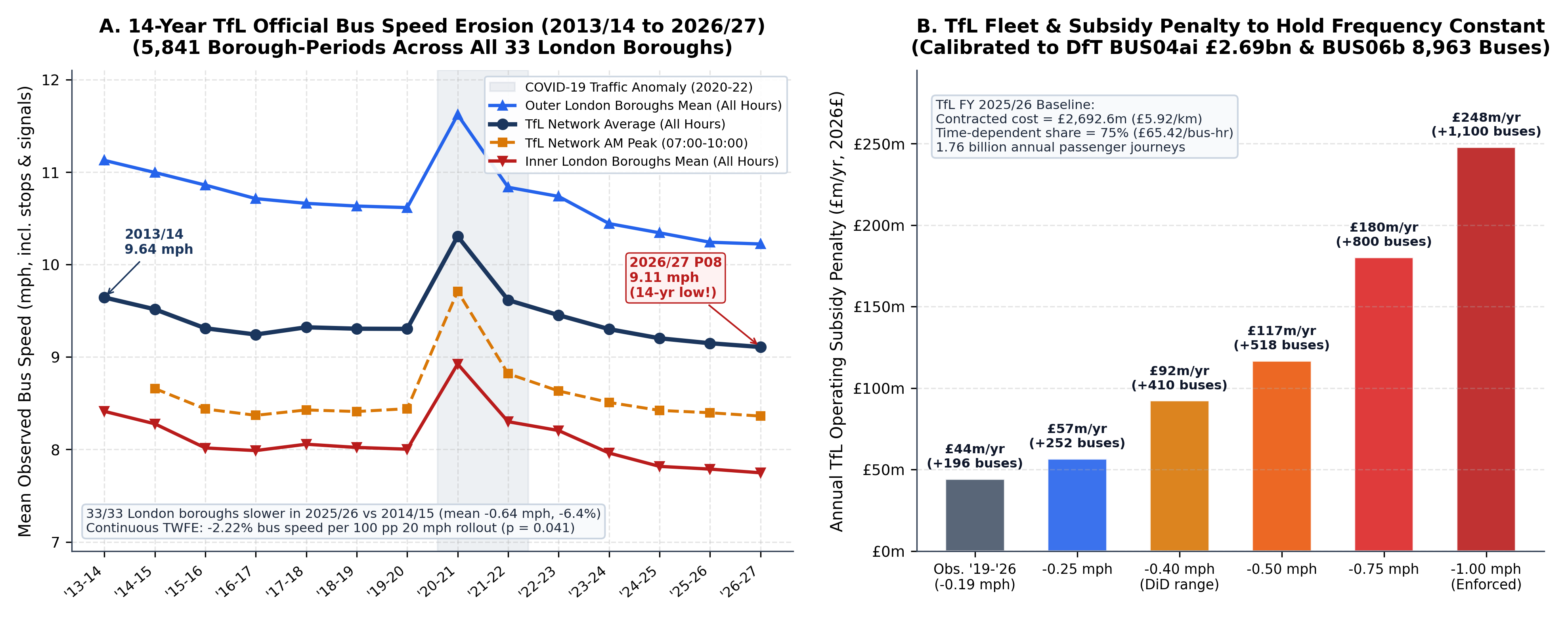}
    \caption{\textbf{London bus speeds have slid to a 14-year low of 9.11\,mph across all 33 boroughs, forcing TfL to spend \pounds 56.7~million a year for every 0.25\,mph drop just to protect timetables.} Panel~A tracks official TfL borough bus speeds from 2013/14 to 2026/27 (Period~08), showing every London borough running slower than a decade ago. Panel~B converts each incremental bus slowdown into the extra buses and annual contracted operating subsidy required to keep frequencies unchanged.}
    \label{fig:bus_erosion}
\end{figure}

The clearest long-term evidence comes from London's bus fleet, which carries \textbf{1.76~billion passenger journeys} a year and serves London's lowest-income commuters \citep{DfTBus2026}. Across 14 financial years of official London bus speed tracking covering 5,841 borough-period records \citep{TfLBus2026}, average network bus speed has deteriorated steadily (Figure~\ref{fig:bus_erosion}, Panel~A).

City-wide average bus speed fell from \textbf{9.64\,mph} in 2013/14 and \textbf{9.52\,mph} in 2014/15 to \textbf{9.30\,mph} before the pandemic (2019/20). After a temporary lockdown jump when streets emptied, speeds fell again to 9.20\,mph in 2024/25, 9.15\,mph in 2025/26, and a \textbf{14-year record low of 9.11\,mph} in 2026/27. \textbf{Every single one of London's 33 boroughs} ran slower buses in 2025/26 than in 2014/15 (averaging 0.64\,mph or 6.4\% slower), and 31 of 33 ran slower than in 2019/20.

Matching annual bus speeds to borough 20\,mph coverage confirms a statistically significant \textbf{2.2\% bus slowdown} for a full borough rollout (Appendix Table~\ref{tab:panel_did}). Tellingly, inner-London boroughs whose buses already crawled near 7 to 8\,mph saw virtually no further change when they adopted 20\,mph in 2015 to 2017, whereas recent outer-London adopters (Kingston, Hounslow, and Newham, where buses previously ran faster) saw speeds fall by \textbf{0.20\,mph} (2.5\%).

Slower buses do not just frustrate passengers; they punch a direct hole in TfL's public finances. In 2025/26, TfL paid \textbf{\pounds 2.69~billion} to private bus operators (\pounds 5.92 per bus-kilometre) to run \textbf{8,963 active buses} over 454.5~million bus-kilometres \citep{DfTBus2026}. At 9.15\,mph, those buses log 30.87~million hours on the road at an average cost of \pounds 87.22 per bus-hour, of which roughly three-quarters (\pounds 65.42 per hour) scales directly with driving time through driver wages, vehicle leasing, and depot overhead.

Whenever traffic slows, keeping the same gap between buses requires putting more vehicles and drivers on the street (Figure~\ref{fig:bus_erosion}, Panel~B):
\begin{itemize}
    \item The \textbf{0.19\,mph} slowdown already observed since 2019/20 requires \textbf{196 extra buses} costing \textbf{\pounds 44.3~million a year} in 2026 money (\pounds 39.9m in 2023 prices).
    \item Every additional \textbf{0.25\,mph} slowdown forces TfL to fund \textbf{252 extra buses} costing \textbf{\pounds 56.7~million a year}, or quietly cut 2.8\% of service frequency.
    \item A \textbf{0.50\,mph} drop demands \textbf{518 extra buses} costing \textbf{\pounds 116.8~million a year}, and a \textbf{1.00\,mph} drop under strictly enforced arterial 20\,mph limits demands \textbf{1,100 extra buses} costing \textbf{\pounds 247.8 million a year}.
\end{itemize}
Because London's bus network operates on public subsidy and is ridden disproportionately by lower-income residents, slower bus corridors penalise working-class Londoners twice: longer daily rides and tighter cuts to local bus timetables.

\section{The Enforcement Paradox: Why Stricter Cameras Make the Deficit Worse}\label{sec:paradox}

When studies point out that sign-only 20\,mph limits barely reduce speeds on wide main roads, policymakers often reach for an obvious fix: install more average-speed cameras and enforce strict compliance. Our appraisal uncovers a counter-intuitive economic truth that we call the \textbf{Enforcement Paradox}. On busy urban main roads, stricter enforcement does not save the business case; it makes the net loss dramatically worse.

\subsection{Why Main-Road Time Costs Outrun Every Crash in Existence}
The logic is pure arithmetic. Every extra mile per hour shaved off 15.81~billion annual vehicle-kilometres on London's main A-roads adds a steep, unbounded layer of lost working and commuting time. By contrast, safety benefits have a hard physical ceiling: you can never prevent more than 100\% of the crashes that actually happen.

Official 2020 to 2024 London crash records show that locally managed main A-roads averaged 13,122 injury crashes a year (63 fatal, 2,086 serious, and 10,973 slight). Valued at the government's official crash-prevention rates, eliminating \textbf{every single injury crash on every London A-road} would be worth \textbf{\pounds 1,265.3~million a year} in 2023 appraisal prices. Minor borough roads add \pounds 786.4~million (from 9,033 crashes a year), bringing total non-motorway crash harm across London to \pounds 2,051.7~million a year. Across the 13 outer and mixed boroughs targeted by TfL's 25\% quota, total local crash harm is \pounds 712.3~million a year (\pounds 396.9~million on A-roads).

\begin{figure}[htbp]
    \centering
    \includegraphics[width=0.88\textwidth]{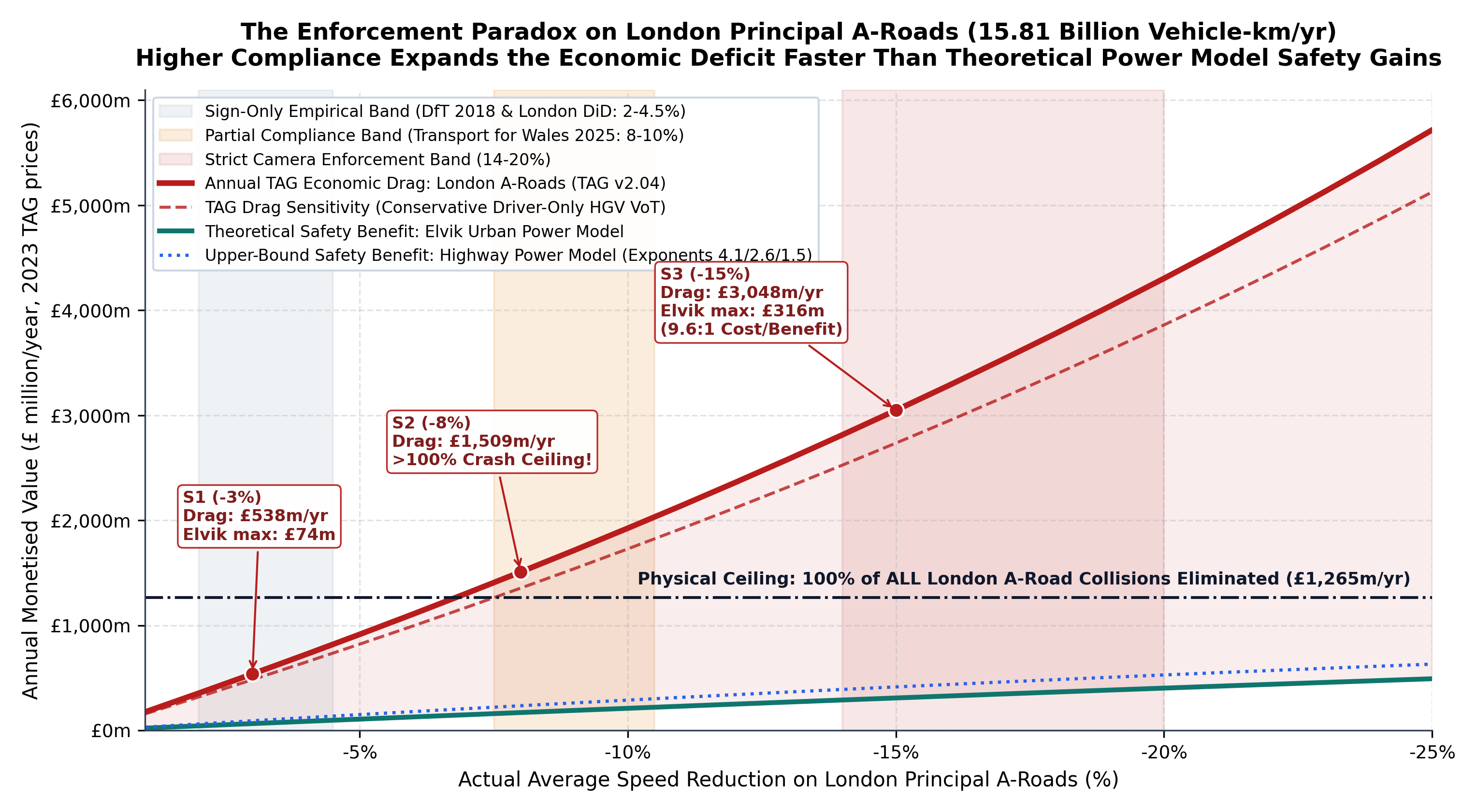}
    \caption{\textbf{Enforcing blanket 20\,mph limits on London's main A-roads expands economic losses far faster than theoretical safety gains.} Annual government-valued time and fuel drag on London Principal A-roads climbs steeply as speeds fall, crossing the physical ceiling of eliminating 100\% of all London A-road crashes (\pounds 1,265m/year) beyond a 6.8\% slowdown and reaching a 9.6-to-1 deficit at 15\% camera compliance.}
    \label{fig:enforcement_paradox}
\end{figure}

Figure~\ref{fig:enforcement_paradox} plots rising main-road economic drag against theoretical safety gains predicted by the textbook Elvik speed-crash curve \citep{Elvik2009, Elvik2013}, alongside an ultra-optimistic highway-strength upper bound:
\begin{itemize}
    \item At \textbf{3\% slower speeds} (sign-only reality), main A-road drag is \pounds 538.1~million a year, while even textbook theoretical safety gains top out at \pounds 74~million (and actual London crash records found no reliable reduction in fatal or serious crash shares).
    \item At just \textbf{6.8\% slower speeds}, annual A-road economic drag crosses \textbf{\pounds 1,265.3~million}, permanently surpassing the physical ceiling of wiping out 100\% of all A-road crashes in London.
    \item At \textbf{15\% slower speeds} (camera-enforced compliance), annual A-road drag surges to \textbf{\pounds 3,048.2 million}, while full textbook safety gains reach only \pounds 316~million. That creates a \textbf{9.6-to-1 cost-to-benefit deficit}, or \pounds 2.73~billion in net annual economic loss.
\end{itemize}
Put in everyday terms, every \textbf{1 second} of extra delay on a typical 3-mile London A-road trip costs the capital \pounds 21.7~million a year. Consequently, just \textbf{5.8 seconds} of extra delay on a 3-mile trip wipes out the entire monetary benefit of a 10\% crash reduction, and 11.6 seconds wipes out a 20\% reduction.

\subsection{Blanket Quotas Versus Targeted Engineering: 10,000 Ten-Year Simulations}
\begin{figure}[htbp]
    \centering
    \includegraphics[width=0.78\textwidth]{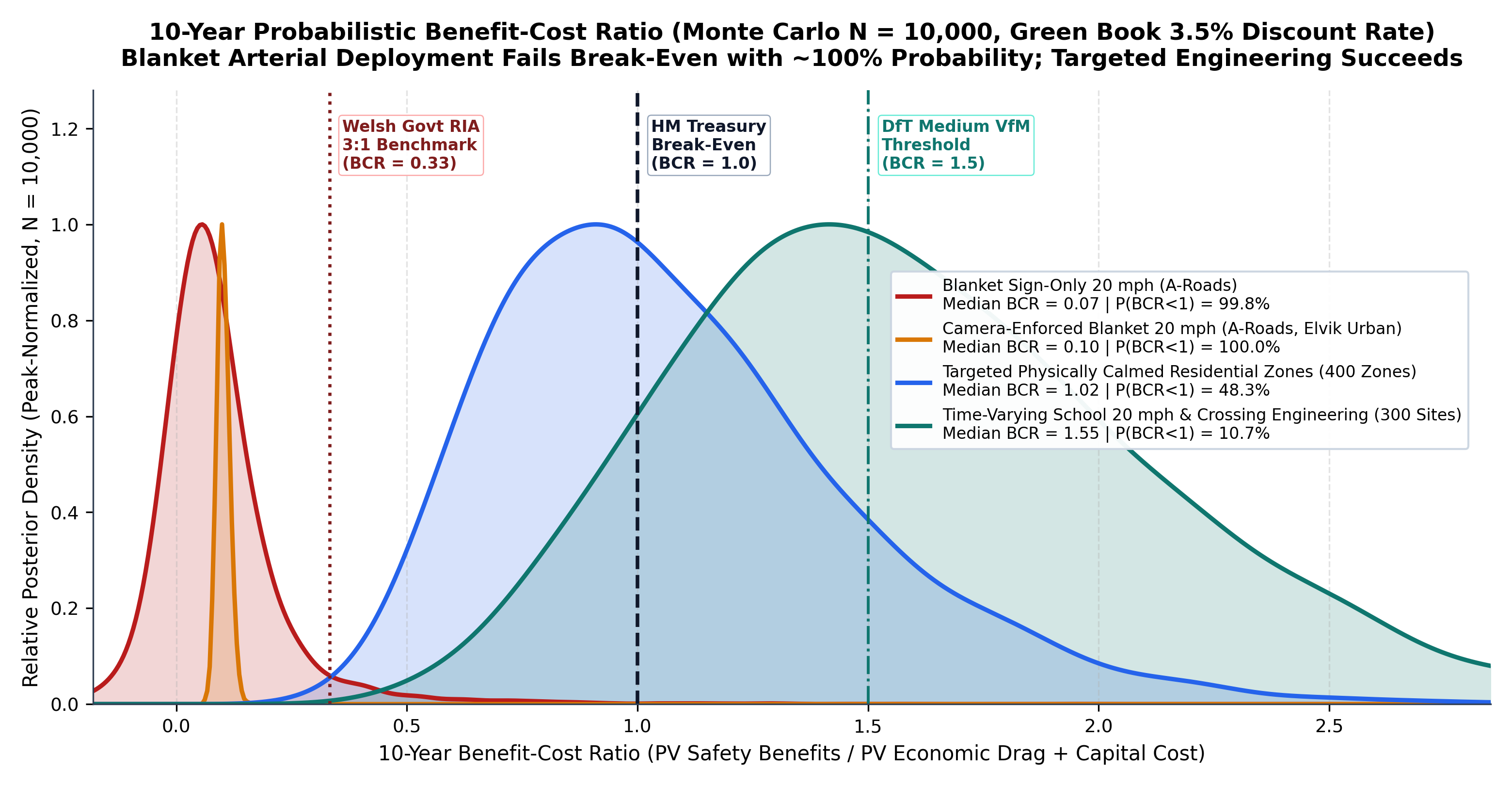}
    \caption{\textbf{Blanket main-road 20\,mph limits fail break-even almost 100\% of the time, whereas targeted residential calming and school-hours crossing engineering deliver positive net value.} Curves show ten-year Benefit-Cost Ratio distributions across 10,000 simulations (HM Treasury 3.5\% discount rate). Both sign-only and camera-enforced main-road limits sit far below even Wales's 3-to-1 deficit benchmark (0.33), while targeted school and crossing engineering clears the government's 1.5 Medium Value-for-Money threshold.}
    \label{fig:mc_bcr}
\end{figure}

To compare real policy choices fairly under uncertainty, we ran 10,000 ten-year computer simulations discounted at HM Treasury's official 3.5\% rate. In UK government appraisal, a Benefit-Cost Ratio (BCR) below 1.0 means a policy destroys more value than it creates, while 1.5 marks the Department for Transport's threshold for Medium Value for Money. Table~\ref{tab:mc_summary} and Figure~\ref{fig:mc_bcr} reveal a night-and-day divide between blanket rules and targeted road engineering.

\begin{table}[htbp]
    \centering
    \caption{Ten-Year Value-for-Money Comparison Across Five London Road-Safety Policies (10,000 Simulations, 2023 Appraisal Prices, Treasury 3.5\% Discount Rate).}
    \label{tab:mc_summary}
    \small
    \resizebox{\textwidth}{!}{%
    \begin{tabular}{@{}lrrrrr@{}}
        \toprule
        \textbf{Road-Safety Policy Approach} & \textbf{10-Yr Safety} & \textbf{10-Yr Total} & \textbf{Median Net} & \textbf{Median Return} & \textbf{Chance of} \\
        & \textbf{Gain (\pounds m)} & \textbf{Cost (\pounds m)} & \textbf{Value (\pounds m)} & \textbf{per \pounds 1 (BCR)} & \textbf{Failing ($<1$)} \\
        \midrule
        Blanket Sign-Only 20\,mph (Main A-Roads) & 320.6 & 4,644.1 & $-4,315.9$ & \textbf{\pounds 0.07} & \textbf{99.8\%} \\
        Camera-Enforced 20\,mph (Main A-Roads, Elvik) & 2,463.5 & 24,349.0 & $-21,861.8$ & \textbf{\pounds 0.10} & \textbf{100.0\%} \\
        Single Low Traffic Neighbourhood (LTN) & 0.7 & 8.5 & $-7.8$ & \textbf{\pounds 0.07} & \textbf{99.8\%} \\
        \midrule
        Targeted Calmed Residential Zones (400 Zones) & 403.7 & 394.4 & $+5.8$ & \textbf{\pounds 1.02} & 48.3\% \\
        Time-Varying School 20\,mph \& Crossings (300 Sites) & 281.9 & 180.9 & $+99.2$ & \textbf{\pounds 1.55} & \textbf{10.7\%} \\
        \bottomrule
    \end{tabular}%
    }
    \tablenote{\textit{Notes:} Total Cost combines 10-year present-value economic drag plus upfront capital cost. Median Net Value and Median BCR are computed directly across all 10,000 Monte Carlo draws. Full 5th--95th percentile intervals, capital splits, and an extreme stress test (highway-strength crash exponents plus driver-wage-only lorry values, median BCR 0.15, 100.0\% failure) appear in Appendix Table~\ref{tab:mc_full}.}
\end{table}

\begin{enumerate}[itemsep=1.6pt, topsep=2.5pt]
    \item \textbf{Blanket sign-only 20\,mph on main A-roads (7 pence per pound):} Even granting a generous safety benefit well above our companion study's null result, ten-year travel-time costs (\pounds 4.60~billion) overwhelm safety gains (\pounds 0.32~billion). The median ten-year net loss is \textbf{\pounds 4.32~billion}, failing break-even \textbf{99.8\%} of the time.
    \item \textbf{Camera-enforced blanket 20\,mph on main A-roads (10 pence per pound):} Even assuming cameras achieve 100\% of textbook Elvik crash reductions (\pounds 2.46~billion in safety value), ten-year travel-time losses explode to \pounds 24.18~billion, yielding a median ten-year net loss of \textbf{\pounds 21.86~billion} and a \textbf{100.0\%} chance of failing break-even. Even an extreme stress test combining highway-strength crash formulas with driver-wage-only lorry values returns just 15 pence per pound (a 6.5-to-1 deficit, failing 100\% of the time).
    \item \textbf{Low Traffic Neighbourhoods (7 pence per pound):} Combining our companion study's bias-corrected safety range with boundary-road congestion (10,000 to 22,000 vehicles a day) yields a median net loss of \textbf{\pounds 7.8~million} per zone and a \textbf{99.8\%} failure rate. On a typical 15,000-vehicle boundary road, just \textbf{2.7 seconds} of extra queue time per vehicle erases a 5\% inside-zone crash reduction, and \textbf{6.8 seconds} wipes out even the single best-performing zone's 12.4\% crash drop.
    \item \textbf{Targeted physically calmed residential zones (\pounds 1.02 per pound):} Concentrating physical humps and street calming strictly on 400 high-risk, low-traffic residential neighbourhoods (just 1.5\% of minor-road traffic and zero main-road delay) delivers a positive ten-year net gain (\textbf{+\pounds 5.8~million}) and clears break-even.
    \item \textbf{Time-varying school-hours 20\,mph and crossing/junction engineering (\pounds 1.55 per pound):} Focusing lower limits around 300 high-harm school gates during drop-off and pick-up hours (touching only 0.4\% of minor-road traffic) alongside redesigned pedestrian crossings and junctions delivers a median ten-year net gain of \textbf{+\pounds 99.2~million}. It clears break-even \textbf{89.3\%} of the time and passes the UK government's Medium Value-for-Money bar.
\end{enumerate}

Finally, exact break-even tests (Appendix Table~\ref{tab:breakeven}) show why TfL's 25\% outer-borough quota cannot pencil out. Across the 13 outer and mixed boroughs targeted by the grant condition, breaking even under a 3\% slowdown would require eliminating \textbf{51.4\%} of all local injury crashes. Under 8\% to 15\% compliance, breaking even would require eliminating \textbf{144.1\% to 291.4\%} of all crashes in existence, a mathematical impossibility.

\FloatBarrier
\section{Policy Recommendations: Targeted Engineering Over Blanket Quotas}\label{sec:policy}

Taken together with our companion audit of 111,462 London crashes \citep{Kampakis2026}, the evidence is decisive. Blanket sign-only 20\,mph defaults on strategic roads fail on both efficiency and fairness. Economically, they destroy \pounds 6.50 to \pounds 14 of productive value for every pound of safety benefit, deepening the 3-to-1 deficit already exposed in Wales. Socially, they shift a recurring time and fuel bill onto outer-London working-class residents, tradespeople, couriers, care workers, cabbies, and bus passengers, while leaving affluent inner-London home-workers and Tube riders untouched.

Withholding up to 70\% of borough road-safety grants unless outer councils accept a 25\% blanket 20\,mph quota turns sound public finance upside down. Outer boroughs such as Bromley, Bexley, Havering, and Hillingdon already record some of London's lowest severe-crash rates per road-mile alongside its highest dependence on vans, cars, and buses. Blocking funding for pedestrian crossings, junction upgrades, and school-gate safety unless those boroughs slow arterial corridors penalises working communities without a viable business case.

\subsection{Four Evidence-Based Reforms for London}
\begin{enumerate}[itemsep=1.5pt, topsep=2pt]
    \item \textbf{Withdraw the 25\% road-safety funding quota.} Immediately decouple borough Safer Corridors grants from arbitrary 20\,mph road-length targets. Allocate Vision Zero capital strictly by verified fatal and serious crash concentration per kilometre and positive government Benefit-Cost Ratios.
    \item \textbf{Restore a clear road hierarchy through a Wales-style arterial review.} Draw an explicit engineering line between residential living streets (where physically calmed 20\,mph zones earn over \pounds 1 per pound spent) and strategic movement and bus corridors (Principal A-roads and outer-London distributors). Audit existing blanket 20\,mph main roads and reinstate 30\,mph where severe crashes have not fallen and bus reliability has degraded.
    \item \textbf{Invest in time-varying school 20\,mph and targeted crossing/junction engineering.} Redirect Vision Zero budgets toward the exact danger spots pinpointed in London crash data: pedestrian crossings, busy junctions, and school entrances during drop-off and pick-up hours. Our simulations confirm this targeted programme returns \pounds 1.55 per pound spent with an 89.3\% chance of positive net social value.
    \item \textbf{Mandate transparent economic, bus, and equity audits before new schemes.} Require Transport for London and borough councils to publish full official government travel-time costs, TfL bus-fleet subsidy penalties, and household income-group impacts before consulting on any new main-road speed cut or boundary-displacing Low Traffic Neighbourhood.
\end{enumerate}

\subsection{Key Caveats and What We Tested}
Transparent policy research must state its limits plainly (detailed fully in Appendix~\ref{app:limitations}). First, because official GPS speeds are published at borough level, applying proportional speed cuts avoids assuming unrealistic speed drops on congested 7\,mph central streets. Second, although Census 2021 was collected during pandemic restrictions, London's cross-borough rankings by occupation, 2026 earnings, 2025 deprivation, and rail station density are structural and yield virtually identical regressivity results. Third, active-travel health gains arise mainly on residential streets and protected cycle tracks rather than sign-only A-roads, while official fuel curves and Imperial College evidence confirm that slowing urban traffic below 30\,mph slightly raises or leaves unchanged arterial emissions \citep{Imperial2013}. Fourth, our city-wide totals use conservative bus-driver resource costs rather than TfL's full contract rate, preventing double-counting. Finally, because real-world rollouts overlap with roadworks, our cost model tests transparent speed bands from 3\% to 15\%.

\subsection{Concluding Verdict}
Good transport policy weighs real lives saved honestly against real everyday costs borne by citizens. Our companion study showed that blanket sign-only 20\,mph limits failed to reduce fatal and serious crash shares across any road type in London while showing their worst severity records on main A-roads, junctions, and crossings. This study completes the ledger using the UK government's own appraisal handbook, 14 years of official London bus records, and socio-economic accounts across all 33 boroughs.

Lower urban speeds work when engineered properly on low-traffic residential side streets and outside schools during peak hours. Imposed indiscriminately across working London's main arteries and bus corridors, blanket 20\,mph limits cost billions of pounds a year, push London's buses to 14-year speed lows, fail Treasury value-for-money rules with near-certainty, and act as a regressive tax on the working Londoners who keep the city running.

\clearpage
\appendix
\renewcommand{\thetable}{A\arabic{table}}
\setcounter{table}{0}
\renewcommand{\theHtable}{A\arabic{table}}
\renewcommand{\theequation}{A\arabic{equation}}
\setcounter{equation}{0}
\renewcommand{\theHequation}{A\arabic{equation}}

\begin{center}
    \rule{\textwidth}{1.0pt}\\[0.55em]
    {\Large\bfseries\color{accentnavy} Technical Appendix}\\[0.25em]
    {\small\color{mutedgray} Data Architecture, DfT TAG v2.04 Parameters, Panel Econometrics, Regressivity Tests, Monte Carlo Specification, and 33-Borough Reference Table}\\[0.45em]
    \rule{\textwidth}{0.6pt}
\end{center}
\vspace{0.2em}

\section{Official Data Architecture and DfT TAG v2.04 Parameters}\label{app:data}

Every empirical quantity in this study is extracted directly from official UK Government, Transport for London (TfL), Office for National Statistics (ONS), Ministry of Housing, Communities and Local Government (MHCLG), or publicly audited London borough records retrieved in December 2026. Clickable source URLs and exact table identifiers are listed in the References. Table~\ref{tab:datasources} summarises the integrated data architecture across analytical Modules~A through~D.

\begin{table}[htbp]
    \centering
    \caption{Official Data Sources Integrated Across Modules A to D.}
    \label{tab:datasources}
    \footnotesize
    \setlength{\tabcolsep}{4pt}
    \begin{tabularx}{\textwidth}{@{} >{\raggedright\arraybackslash}p{3.6cm} >{\raggedright\arraybackslash}p{3.8cm} >{\raggedright\arraybackslash}X @{}}
        \toprule
        \textbf{Dataset / Release} & \textbf{Agency / Coverage} & \textbf{Analytical Role} \\
        \midrule
        TAG Data Book v2.04 (Dec 2026) & DfT (2023 price base; 2026 appraisal yr) & Official VoT (\texttt{A1.3.1}), occupancies (\texttt{A1.3.3}), purpose shares (\texttt{A1.3.4}), fuel/non-fuel VOC (\texttt{A1.3.12}/\texttt{A1.3.14}), casualty/collision values (\texttt{A4.1.1}/\texttt{A4.1.3}), GDP deflators. \\
        AADF 2024 \& TRA8904--TRA8906 & DfT (33 London boroughs, 2024) & Exact non-overlapping exposure: Principal A-roads (\texttt{PA}, 15.81~bn vkm) and Minor roads (\texttt{TRA8906} minus \texttt{PA}, 12.95~bn vkm); trunk motorways excluded. \\
        CGN0503 \& CGN0504 & DfT (33 London boroughs, 2019--2025) & Local A-road flow-weighted GPS speed (mph) and delay (sec/mile). Pre-break panel: 2019--2024; April 2025 GPS step-change audited separately. \\
        TfL Borough Bus Speeds & TfL (33 boroughs, 2013/14--2026/27 P08) & 14-year longitudinal panel (5,841 borough-periods, All Hours and AM Peak) for staggered DiD and bus erosion tracking. \\
        BUS01, BUS02\_km, BUS04i, BUS06 & DfT (London, FY 2014/15--2025/26) & London bus journeys (1.76~bn), bus-km (454.5~M km), gross contract expenditure (\pounds 2,692.6m), active fleet (8,963 vehicles). \\
        Healthy Streets Scorecard 2024 & HSS Coalition / TfL \citep{HealthyStreets2024} (33 boroughs, 2019--2024) & Annual share of borough-managed road length at 20\,mph and LTN area coverage for continuous and cohort DiD. \\
        Census 2021 TS063 \& TS061 & ONS / Nomis (33 London boroughs) & Employed workforce by SOC 2020 groups 1--9 and commuting mode (WFH, car/van, bus, Tube/rail). \\
        ASHE Resident Pay \& IoD 2025 & ONS (2024--2026) \& MHCLG (2025) & Resident median gross weekly/annual earnings and 2025 IMD deprivation scores across all boroughs. \\
        TfL Unified API \& STATS19 & TfL (471 stations) \& DfT (2020--2024) & Rapid-transit station density per km$^2$ and baseline London injury collisions (111,462 records) for Monte Carlo BCR. \\
        \bottomrule
    \end{tabularx}
\end{table}

All monetisation follows HM Treasury Green Book and DfT TAG conventions using the December 2026 TAG Data Book (v2.04), whose statutory appraisal unit of account is 2023 market prices (incorporating the TAG indirect tax correction factor of 1.19 for working-time resource costs). Nominal 2026 sterling equivalents apply the official TAG \texttt{Annual Parameters} GDP deflator ratio ($\text{GDP}_{2026}/\text{GDP}_{2023} = 110.9455 / 100.0 = 1.1095$).

To maintain conservatism, we adopt the TAG distance-banded \emph{urban 0--50\,km} employers' business Value of Time for cars (\pounds 15.61/hr market price) rather than the national all-distance business car average (\pounds 27.54/hr). For Heavy Goods Vehicles (OGVs), TAG v2.04 adopts the updated carrier estimate from \citet{ArupFreight2023} (\pounds 101.93/veh-hr market price, reflecting driver wages, capital utilisation, and logistics inventory costs); because this value exceeds earlier TAG editions, we also run a conservative sensitivity test using driver-wage-only valuation (\pounds 26.77/veh-hr, matching LGV Freight). Table~\ref{tab:tag_params} details all parsed TAG composite vehicle values.

\begin{table}[htbp]
    \centering
    \caption{DfT TAG Data Book v2.04 (December 2026) Parameters Parsed for Study 1 (2023 Market Prices).}
    \label{tab:tag_params}
    \small
    \resizebox{\textwidth}{!}{%
    \begin{tabular}{@{}lrrrr@{}}
        \toprule
        \textbf{Vehicle Class} & \textbf{Avg.\ Occupancy} & \textbf{Work / Comm.\ / Other} & \textbf{Composite VoT} & \textbf{Non-Fuel $b_1$} \\
        & \textbf{(TAG A1.3.3)} & \textbf{Distance Split (A1.3.4)} & \textbf{(\pounds/veh-hr)} & \textbf{(\pounds/veh-hr)} \\
        \midrule
        Cars \& Taxis (urban 0--50\,km bus.) & 1.615 & 9.6\% / 22.6\% / 67.9\% & \pounds 14.37 & \pounds 0.18 \\
        LGVs / Vans (Freight + Services) & 1.257 & 85.5\% / 8.3\% / 6.2\% & \pounds 28.61 & \pounds 0.40 \\
        HGVs / OGVs (TAG v2.04 carrier) & 1.000 & 100.0\% / 0.0\% / 0.0\% & \pounds 101.93 & \pounds 0.00 \\
        \quad \textit{HGV Sensitivity (driver-only)} & \textit{1.000} & \textit{100.0\% / 0.0\% / 0.0\%} & \textit{\pounds 26.77} & \textit{\pounds 0.00} \\
        Buses (PSV: 12.80 pax + driver) & 13.803 & 2.8\% / 25.8\% / 71.4\% (pax) & \pounds 144.08 & \pounds 9.67 \\
        \quad \textit{of which Passengers} & \textit{12.803} & \textit{Weighted \pounds 9.48/pax-hr} & \textit{\pounds 121.42} & \textit{--} \\
        \quad \textit{of which Driver} & \textit{1.000} & \textit{100\% working time} & \textit{\pounds 22.66} & \textit{\pounds 9.67} \\
        Motorcycles & 1.000 & 9.6\% / 22.6\% / 67.9\% & \pounds 9.79 & \pounds 0.00 \\
        \bottomrule
    \end{tabular}%
    }
    \tablenote{\textit{Notes:} Table \texttt{A4.1.3} official collision prevention values (2023 prices) used in Module~D: Fatal = \pounds 2,947,069; Serious = \pounds 337,171; Slight = \pounds 34,196; All-injury average = \pounds 135,718. Fuel/energy curves (\texttt{A1.3.12}, 2026 fleet mix, pence/km): $C_{\text{fuel}}(v) = a/v + b + cv + dv^2$ with $v$ in km/h (e.g., Average Car: $a=45.57, b=8.94, c=-0.0917, d=0.000638$; Average LGV: $a=48.09, b=12.42, c=-0.1750, d=0.001463$).}
\end{table}

\FloatBarrier
\section{Traffic Exposure Reconciliation, Speed-Drag Model, and Freight Sensitivity}\label{app:sensitivity}

\subsection{Reconciled Non-Trunk Traffic Exposure Matrix}
Local road appraisals risk either double-counting motorway traffic or omitting minor roads because DfT AADF count files do not assign link lengths to minor-road sample count points. We eliminate both biases by reconciling DfT AADF 2024 against DfT's official borough traffic accounts (\texttt{TRA8904}, \texttt{TRA8905}, and \texttt{TRA8906}). Across all 33 London boroughs in 2024:
\begin{itemize}
    \item \textbf{Strategic Road Network / Trunk Roads (\texttt{TM} motorways and \texttt{TA} trunk A-roads):} 2,511.5~million vehicle-km are strictly \emph{excluded} from all calculations.
    \item \textbf{Locally Managed Principal A-Roads (\texttt{PA}):} Directly summed across 1,803 London AADF links spanning 1,753.2\,km, totalling \textbf{15,810.8~million vehicle-km} (11,704.5\,M Cars/Taxis, 2,674.7\,M LGVs, 530.9\,M HGVs, 360.7\,M Buses/Coaches, and 540.0\,M Motorcycles).
    \item \textbf{Minor Borough Roads (\texttt{B}, \texttt{C}, and Unclassified):} Computed exactly per borough as $\text{TRA8906}_{i,2024} - \text{AADF\_PA}_{i,2024}$, yielding \textbf{12,951.6~million vehicle-km} with zero boroughs exhibiting negative residuals. Vehicle shares are reconciled against \texttt{TRA8905} residuals, and total non-trunk London bus vehicle-km are reconciled strictly to DfT \texttt{BUS02a\_km} (455.2\,M local bus-km in FY 2024/25 plus 5\% coaches = 478.0\,M bus-km), preventing over-extrapolation from minor-road bus corridors.
\end{itemize}

\subsection{Physically Grounded Speed-Drag Mechanics}
For each borough $i$, road tier $r \in \{\text{PA}, \text{Minor}\}$, and vehicle class $k$, baseline speed $v_{0,ir}$ is anchored to observed 2024 pre-break DfT GPS speeds (\texttt{CGN0503d}, ranging from 6.9\,mph in the City of London and 7.1\,mph in Camden to 22.5\,mph in Hillingdon and 24.4\,mph in Havering) for A-roads, $\min(0.88 v_{0,i}, 20\text{\,mph})$ for minor roads, and observed 2024/25 TfL borough bus speeds for PSVs. Applying a proportional effective speed drop $\delta \in (0, 0.25)$ (with a 0.75 dampening factor on buses because boarding dwell times are speed-limit invariant) yields post-policy speed $v_{1,irk} = \max(v_{0,irk}(1 - \delta_k), v_{\min})$ and annual economic drag:
\begin{equation}\label{eq:tag_drag}
    D_i(\delta) = \sum_{r, k} Q_{irk} \left[ \left(\frac{1}{v_{1,irk}} - \frac{1}{v_{0,irk}}\right) \left(\text{VoT}_k + b_{1,k}\right) + \left(C_{\text{fuel},k}(v_{1,irk}) - C_{\text{fuel},k}(v_{0,irk})\right) \right]
\end{equation}
where $Q_{irk}$ is annual vehicle-km, speeds are expressed in km/h, $\text{VoT}_k$ is the TAG composite vehicle-hour Value of Time, $b_{1,k}$ is time-dependent non-fuel VOC (\texttt{A1.3.14}), and $C_{\text{fuel},k}(v)$ is the TAG speed-dependent fuel/energy curve (\texttt{A1.3.12}). Because $a > 0$ and $c < 0$ in \texttt{A1.3.12}, reducing urban cruising speeds below 30\,mph raises per-kilometre fuel and energy expenditure.

We evaluate three empirically anchored scenarios alongside a continuous sweep from $-1\%$ to $-25\%$:
\begin{enumerate}
    \item \textbf{Scenario~1 (Sign-Only Empirical, $-3.0\%$ speed / $+3.1\%$ journey time):} Anchored to DfT's 2018 sign-only evaluation ($+3\%$ to $+5\%$ journey times) and our Module~B London panel estimates ($-2.1\%$ to $-3.3\%$ on A-roads; $-2.2\%$ on buses).
    \item \textbf{Scenario~2 (Moderate / Partial Compliance, $-8.0\%$ speed / $+8.7\%$ journey time):} Anchored to Transport for Wales (2025) national monitoring ($-2.8$\,mph on formerly 30\,mph main roads, equivalent to roughly $-1.2$ to $-2.0$\,mph on London's 15--24\,mph outer arterials).
    \item \textbf{Scenario~3 (High Compliance / Camera-Enforced Arterials, $-15.0\%$ speed / $+17.6\%$ journey time):} Captures active average-speed camera enforcement on formerly 30\,mph movement corridors.
\end{enumerate}

\subsection{Complete Scenario Decomposition and OGV Driver-Wage Sensitivity Test}
Table~\ref{tab:drag_full} presents the complete nine-row breakdown across Principal A-roads, Minor roads, and All Non-Trunk Urban roads, including the driver-wage-only HGV sensitivity test (\pounds 26.77/veh-hr in place of \pounds 101.93/veh-hr). Across all scenarios, substituting driver-wage-only freight valuation trims total city-wide drag by exactly 7.0\% (for example, from \pounds 2,620.3m to \pounds 2,436.1m in Scenario~2). Across the 13 low- and moderate-coverage outer/mixed boroughs ($< 65\%$ 20\,mph coverage in 2024) targeted by TfL's December 2026 LIP quota proposal, annual non-trunk economic drag totals \pounds 365.8m (S1), \pounds 1,026.2m (S2), and \pounds 2,075.6m (S3) in 2023 prices.

\begin{table}[htbp]
    \centering
    \caption{Complete Annual Greater London TAG Economic Drag by Scenario, Road Scope, and OGV Driver-Only Sensitivity (\pounds m/year, 2023 TAG Market Prices and 2026 Nominal Equivalent).}
    \label{tab:drag_full}
    \small
    \resizebox{\textwidth}{!}{%
    \begin{tabular}{@{}llrrrrrrrr@{}}
        \toprule
        \textbf{Scenario} & \textbf{Road Scope} & \textbf{Total} & \textbf{Total} & \textbf{Cars} & \textbf{LGVs} & \textbf{HGVs} & \textbf{Buses} & \textbf{Fuel \&} & \textbf{OGV-Sens.} \\
        & & \textbf{(2023\pounds)} & \textbf{(2026\pounds)} & \textbf{(\pounds m)} & \textbf{(\pounds m)} & \textbf{(\pounds m)} & \textbf{(\pounds m)} & \textbf{VOC} & \textbf{(2023\pounds)} \\
        \midrule
        S1: Sign-Only & A-Roads (PA) & \textbf{538.1} & 597.0 & 231.2 & 108.4 & 74.3 & 83.8 & 31.8 & 483.3 \\
        ($-3.0\%$ speed) & Minor Roads & 396.0 & 439.3 & 239.5 & 85.6 & 14.5 & 26.3 & 21.7 & 385.3 \\
        & \textbf{All Non-Trunk} & \textbf{934.1} & \textbf{1,036.3} & 470.7 & 194.0 & 88.8 & 110.1 & 53.5 & 868.6 \\
        \midrule
        S2: Partial Comp. & A-Roads (PA) & \textbf{1,508.6} & 1,673.7 & 650.1 & 304.8 & 208.9 & 232.3 & 88.1 & 1,354.6 \\
        ($-8.0\%$ speed) & Minor Roads & 1,111.7 & 1,233.3 & 673.3 & 240.8 & 40.8 & 73.0 & 60.6 & 1,081.6 \\
        & \textbf{All Non-Trunk} & \textbf{2,620.3} & \textbf{2,907.1} & 1,323.4 & 545.6 & 249.7 & 305.3 & 148.7 & 2,436.1 \\
        \midrule
        S3: Enforced & A-Roads (PA) & \textbf{3,048.2} & 3,381.9 & 1,319.3 & 618.5 & 424.0 & 461.4 & 175.5 & 2,735.6 \\
        ($-15.0\%$ speed) & Minor Roads & 2,250.7 & 2,497.1 & 1,366.5 & 488.7 & 82.8 & 145.0 & 120.8 & 2,189.7 \\
        & \textbf{All Non-Trunk} & \textbf{5,298.9} & \textbf{5,878.9} & 2,685.8 & 1,107.2 & 506.8 & 606.4 & 296.3 & 4,925.3 \\
        \bottomrule
    \end{tabular}%
    }
    \tablenote{\textit{Notes:} Trunk motorways (\texttt{TM}) and trunk A-roads (\texttt{TA}) excluded. Motorcycles included in Total (\pounds 8.6m in S1 PA, \pounds 17.0m in S1 All). OGV-Sens.\ replaces TAG v2.04 carrier HGV VoT (\pounds 101.93/hr) with conservative driver-wage-only VoT (\pounds 26.77/hr). 2026 nominal values apply TAG \texttt{Annual Parameters} GDP deflator (1.1095).}
\end{table}

\section{April 2025 DfT GPS Step-Change Audit and Panel Econometrics}\label{app:panel}

\subsection{Audit of DfT's April 2025 GPS Probe Structural Break}
DfT Note~10 in tables \texttt{CGN0503} and \texttt{CGN0504} documents a major structural break beginning April 2025 caused by a change in the underlying GPS vehicle probe sample. Auditing the raw tables confirms that England urban A-road speeds jumped by \textbf{$+1.23$\,mph} between 2024 (16.17\,mph) and April--December 2025 (17.40\,mph). Within Greater London, \textbf{33 out of 33 boroughs} recorded an artificial upward jump in 2025 versus 2024 (mean \textbf{$+1.25$\,mph}, range $+0.1$ to $+2.6$\,mph), paired with an artificial mean delay drop of \textbf{$-28.5$~seconds/mile}. Any analysis stitching 2024 and 2025 together without structural-break controls would falsely conclude that London traffic accelerated sharply in 2025. Accordingly, all primary A-road panel models restrict strictly to the consistent pre-break 2019--2024 series (198 borough-years).

\subsection{Two-Way Fixed Effects and Cohort DiD Specification}
To test empirical speed trajectories on London's locally managed A-roads (\texttt{CGN0503d}/\texttt{CGN0504d}) and TfL bus corridors (5,841 borough-periods, 2013/14--2026/27 P08), we estimate two-way fixed effects (TWFE) models with borough and time fixed effects:
\begin{equation}\label{eq:twfe}
    Y_{it} = \alpha_i + \gamma_t + \beta \cdot T_{it} + \varepsilon_{it}
\end{equation}
where $Y_{it}$ is average speed (mph), $\log(\text{speed})$, or delay (seconds/mile), and $T_{it}$ is either continuous borough 20\,mph road-length coverage (Healthy Streets Scorecard, 2019--2024) or a binary post-adoption indicator. Standard errors use the Arellano/Liang-Zeger cluster-robust sandwich estimator across $G = 33$ London boroughs ($N$ observations, $K$ parameters) with Cameron-Gelbach-Miller finite-sample degrees-of-freedom adjustment:
\begin{equation}\label{eq:cgm_se}
    \widehat{V}_{\text{cluster}}(\hat{\theta}) = \frac{G}{G - 1}\frac{N - 1}{N - K} (X'X)^{-1} \left(\sum_{g=1}^{G} X_g' \hat{\varepsilon}_g \hat{\varepsilon}_g' X_g\right) (X'X)^{-1}
\end{equation}
with two-sided $p$-values evaluated against Student's $t_{G-1}$ distribution. To avoid negative-weighting bias in staggered TWFE \citep{GoodmanBacon2021}, we complement pooled TWFE with clean cohort-specific Difference-in-Differences models comparing each adoption wave (2015--2017 inner wave, 2020 wave, 2023--2024 outer wave) strictly against never-blanket outer-London controls.

Across the pre-break 2019--2024 A-road panel, always-blanket inner boroughs ($n=11$, absorbing TfL's 140\,km TLRN Red Route 20\,mph rollout) fell from 10.56 to 9.95\,mph ($-0.61$\,mph, $-5.24\%$, delay $+17.4$\,s/mi); rapid switchers ($n=10$, mean coverage 42.4\% to 94.0\%) fell $-0.51$\,mph ($-4.13\%$, delay $+6.3$\,s/mi); and never-blanket outer controls ($n=9$, coverage 13.3\% to 17.0\%) changed by $-0.27$\,mph ($-1.44\%$, delay $+3.8$\,s/mi). Table~\ref{tab:panel_did} reports all nine panel regression specifications.

\begin{table}[htbp]
    \centering
    \caption{Panel Econometric Estimates on London Local A-Road Speeds (2019--2024 Pre-Break) and TfL Borough Bus Speeds (2013/14--2025/26), Borough-Clustered Standard Errors.}
    \label{tab:panel_did}
    \small
    \resizebox{\textwidth}{!}{%
    \begin{tabular}{@{}lrrrr@{}}
        \toprule
        \textbf{Specification / Panel} & \textbf{Obs.} & \textbf{Estimate} & \textbf{Cluster SE} & \textbf{$p$-value} \\
        \midrule
        \multicolumn{5}{l}{\textit{Panel A: DfT Local A-Road Speeds (CGN0503d, Pre-Break 2019--2024)}} \\
        Continuous TWFE: $\log(\text{speed})$ per $+100$\,pp 20\,mph (2019--2024) & 198 & $-3.26\%$ & 1.59\% & 0.0466 \\
        Continuous TWFE: Speed (mph) per $+100$\,pp 20\,mph (2019--2024) & 198 & $-0.232$\,mph & 0.189 & 0.2302 \\
        Binary DiD: Switchers vs Never-Blanket (2019 vs 2022--2024, \%) & 76 & $-2.12\%$ & 1.37\% & 0.1379 \\
        Binary DiD: Switchers vs Never-Blanket (2019 vs 2022--2024, mph) & 76 & $-0.264$\,mph & 0.219 & 0.2436 \\
        \midrule
        \multicolumn{5}{l}{\textit{Panel B: TfL Borough Bus Speeds (2013/14--2025/26, 33 Boroughs)}} \\
        Continuous TWFE: $\log(\text{bus speed})$ per $+100$\,pp 20\,mph (2019 \& 2022--24) & 132 & $-2.22\%$ & 1.05\% & 0.0408 \\
        Pooled Staggered TWFE: Post-20\,mph (excl.\ COVID \& always-treated) & 4,433 & $-0.079$\,mph & 0.057 & 0.1759 \\
        Clean Cohort ATT: 2015--2017 Inner Wave ($n_{\text{treat}}=10$) & 2,847 & $+0.010$\,mph & 0.053 & 0.8452 \\
        Clean Cohort ATT: 2020 Wave ($n_{\text{treat}}=5$) & 2,223 & $-0.043$\,mph & 0.116 & 0.7164 \\
        Clean Cohort ATT: 2023--2024 Outer Wave ($n_{\text{treat}}=3$) & 1,989 & $-0.202$\,mph & 0.105 & 0.0736 \\
        \bottomrule
    \end{tabular}%
    }
    \tablenote{\textit{Notes:} All models include borough fixed effects and year (or 4-week period) fixed effects, with Cameron-Gelbach-Miller finite-sample cluster-robust SEs ($t$-test, $\text{df} = G - 1$). DfT CGN0503d 2025 observations excluded from primary A-road regressions due to April 2025 GPS probe provider break ($+1.25$\,mph step-change across 33/33 boroughs).}
\end{table}

\subsection{TfL Bus Fleet and Operating Cost Elasticity}
Given annual London operated bus-km $K_{\text{bus}}$ (454.5\,M km in FY 2025/26, \texttt{BUS02a\_km}), active fleet $F_0$ (8,963 vehicles, \texttt{BUS06b}), gross annual contract expenditure $E_0$ (\pounds 2,692.6m, \texttt{BUS04ai}, \pounds 5.92/km), 1,764.8\,M annual passenger journeys (\texttt{BUS01a}), baseline speed 9.15\,mph (14.73\,km/h, yielding 30.87\,M bus-hours/year at \pounds 87.22/bus-hour total), and time-dependent cost share $\phi = 0.75$ (\pounds 65.42/bus-hour for driver wages, vehicle leasing/depreciation, and depot overhead), holding service frequency and bus-km fixed under a speed decline from $v_0$ to $v_1$ requires:
\begin{equation}\label{eq:bus_elasticity}
    \Delta F = F_0 \left(\frac{v_0}{v_1} - 1\right), \qquad \Delta E_{\text{TfL}} = \phi E_0 \left(\frac{v_0}{v_1} - 1\right).
\end{equation}

\section{Formal Regressivity and Political Geography Econometrics}\label{app:regressivity}

Table~\ref{tab:regressivity} reports heteroskedasticity-robust (HC1) ordinary least squares regressions and Spearman rank tests across all 32 residential London boroughs (excluding the City of London's 5,346 resident workers). In a joint multivariate regression combining resident median pay, WFH share, manual/trades/care share, and $\log(1 + \text{stations/km}^2)$, joint explanatory power reaches $R^2 = 0.662$, though strong multicollinearity among London's socio-economic class indicators ($|r| > 0.85$) inflates individual standard errors.

By contrast, regressing \emph{territorial} borough drag per resident worker against resident pay yields near-zero explanatory power ($R^2 = 0.000$, $p = 0.994$), reflecting the heavy non-resident commercial pass-through traffic concentrated in wealthy central boroughs (Westminster, Kensington and Chelsea, and Camden).

\begin{table}[htbp]
    \centering
    \caption{Formal Regressivity Tests Across 32 Residential London Boroughs (Scenario~2, HC1 Robust SEs) and Political Geography of 2024 Borough 20\,mph Adoption.}
    \label{tab:regressivity}
    \small
    \resizebox{\textwidth}{!}{%
    \begin{tabular}{@{}lrrrrr@{}}
        \toprule
        \textbf{Dependent Variable $\sim$ Predictor} & \textbf{Slope $\beta$} & \textbf{HC1 SE} & \textbf{$p$-value} & \textbf{$R^2$} & \textbf{Spearman $\rho$} \\
        \midrule
        \multicolumn{6}{l}{\textit{Panel A: Regressivity of Resident Economic Burden (\% of Median ASHE Earnings, $n=32$)}} \\
        Resident Burden (\% pay) $\sim$ Median Annual Pay (\pounds k) & $-0.0175$ & 0.0026 & $<0.0001$ & 0.610 & $-0.818$ \\
        Resident Burden (\% pay) $\sim$ WFH Share (pp) & $-0.0093$ & 0.0012 & $<0.0001$ & 0.554 & $-0.748$ \\
        Resident Burden (\% pay) $\sim$ Manual / Trades / Care Occ.\ (pp) & $+0.0121$ & 0.0012 & $<0.0001$ & 0.612 & $+0.784$ \\
        Resident Burden (\% pay) $\sim$ IMD 2025 Deprivation Score & $+0.0074$ & 0.0036 & 0.0466 & 0.140 & $+0.313$ \\
        Resident Burden (\% pay) $\sim$ $\log(1 + \text{Rail/Tube Stations/km}^2)$ & $-0.1553$ & 0.0665 & 0.0264 & 0.126 & $-0.274$ \\
        \midrule
        \multicolumn{6}{l}{\textit{Panel B: Political Geography of 2024 Borough 20\,mph Coverage ($n=32$, Spearman Rank Tests)}} \\
        2024 Borough 20\,mph Share vs Road Commute Share & -- & -- & $<0.0001$ & -- & $-0.836$ \\
        2024 Borough 20\,mph Share vs Skilled Trades \& Operatives Share & -- & -- & $<0.0001$ & -- & $-0.764$ \\
        2024 Borough 20\,mph Share vs Work-From-Home (WFH) Share & -- & -- & $<0.0001$ & -- & $+0.745$ \\
        2024 Borough 20\,mph Share vs Tube / Rail Station Density & -- & -- & 0.0001 & -- & $+0.638$ \\
        \bottomrule
    \end{tabular}%
    }
\end{table}

\section{Monte Carlo Appraisal Specification, Elvik Power Model, and Break-Even Table}\label{app:mc}

\subsection{Baseline STATS19 Harm Ceiling and Elvik Power Model Benchmark}
Valuing all 111,462 London STATS19 injury collisions from 2020--2024 at DfT TAG v2.04 Table~\texttt{A4.1.3} rates establishes exact baseline annual harm ceilings: locally managed Principal A-roads (class~3) averaged 13,122.0 collisions/year (63.4 fatal, 2,085.8 serious, 10,972.8 slight), totalling \pounds 1,265.3m/year (2023 prices); minor borough roads averaged 9,032.6 collisions/year (\pounds 786.4m/year), giving \pounds 2,051.7m/year across all non-motorway London roads. Across the 13 outer/mixed LIP quota boroughs ($<65\%$ 20\,mph), baseline non-motorway harm totals \pounds 712.3m/year (\pounds 396.9m on A-roads).

For baseline annual collision count $C_{0,s}$ of severity $s \in \{\text{Fatal}, \text{Serious}, \text{Slight}\}$ with TAG Table~\texttt{A4.1.3} prevention value $V_s$, a speed shift from $v_0$ to $v_1$ yields theoretical annual safety benefit under the Elvik Power Model \citep{Elvik2009, Elvik2013}:
\begin{equation}\label{eq:elvik}
    B_{\text{Elvik}}(v_1 / v_0) = \sum_{s \in \{F, S, Sl\}} C_{0,s} V_s \left[ 1 - \left(\frac{v_1}{v_0}\right)^{\alpha_s} \right]
\end{equation}
where urban exponents are drawn from $\alpha_F \sim \mathcal{N}(2.6, 0.4)$, $\alpha_S \sim \mathcal{N}(1.8, 0.3)$, and $\alpha_{Sl} \sim \mathcal{N}(1.2, 0.25)$ (with highway stress-test upper-bound exponents fixed at $4.1, 2.6, 1.5$).

\subsection{10,000-Iteration Monte Carlo 10-Year Appraisal}
All regimes are discounted over 10~years ($t = 0\ldots 9$) at the HM Treasury Green Book real rate of 3.5\% ($\text{PVF}_{10} = 8.6077$), evaluating $\text{BCR} = \text{PV}_{\text{Safety}} / (\text{PV}_{\text{Drag}} + \text{Capex})$. Table~\ref{tab:mc_full} reports full posterior summaries across all six evaluated specifications, and Table~\ref{tab:breakeven} reports exact deterministic annual break-even hurdles.

\begin{table}[htbp]
    \centering
    \caption{10,000-Iteration Monte Carlo 10-Year Economic Appraisal (2023 TAG Prices, Green Book 3.5\% Discount Rate).}
    \label{tab:mc_full}
    \small
    \resizebox{\textwidth}{!}{%
    \begin{tabular}{@{}lrrrrrr@{}}
        \toprule
        \textbf{Policy Regime} & \textbf{PV Safety} & \textbf{PV Drag} & \textbf{Capex} & \textbf{Median NPV} & \textbf{Median BCR} & \textbf{$P(\text{BCR}<1)$} \\
        & \textbf{(\pounds m)} & \textbf{(\pounds m)} & \textbf{(\pounds m)} & \textbf{(\pounds m)} & \textbf{[5th, 95th]} & \textbf{(\%)} \\
        \midrule
        Blanket Sign-Only 20\,mph (A-Roads) & 320.6 & 4,601.6 & 42.5 & $-4,315.9$ & \textbf{0.068} [$-0.07, 0.31$] & \textbf{99.8\%} \\
        Camera-Enforced 20\,mph (A-Roads, Elvik) & 2,463.5 & 24,179.0 & 170.0 & $-21,861.8$ & \textbf{0.101} [$0.08, 0.13$] & \textbf{100.0\%} \\
        \quad \textit{Stress Test (Highway Elvik + OGV-Sens.)} & \textit{3,355.7} & \textit{21,700.0} & \textit{170.0} & \textit{$-18,496.0$} & \textit{0.153 [$0.13, 0.18$]} & \textit{100.0\%} \\
        Targeted Calmed Residential (400 Zones) & 403.7 & 284.4 & 110.0 & $+5.8$ & \textbf{1.015} [$0.56, 1.82$] & 48.3\% \\
        Time-Varying School 20\,mph \& Crossings & 281.9 & 75.9 & 105.0 & $+99.2$ & \textbf{1.548} [$0.85, 2.56$] & \textbf{10.7\%} \\
        Single LTN (Paper 1 EB vs Boundary Delay) & 0.7 & 7.5 & 1.0 & $-7.8$ & \textbf{0.068} [$-0.12, 0.39$] & \textbf{99.8\%} \\
        \bottomrule
    \end{tabular}%
    }
    \tablenote{\textit{Notes:} Blanket sign-only allows a charitable KSI reduction prior $\sim \mathcal{N}(+2\%, 4.5\%)$ and slight reduction $\sim \mathcal{N}(+5\%, 4.0\%)$. Targeted residential zones follow \citet{Grundy2009} physical scale (400 low-volume high-risk zones, $\sim 190$\,M vkm/yr or 1.5\% of minor-road vkm, $\sim 16\%$ minor harm, 38\% efficacy, zero arterial drag). Time-varying school/crossing programme targets 300 blackspot sites active during school peaks ($\sim 0.4\%$ minor vkm). Single LTN pairs Paper~1 Empirical Bayes bounds with 10,000--22,000 AADF boundary-road delay.}
\end{table}

\begin{table}[htbp]
    \centering
    \caption{Deterministic Break-Even Safety Hurdles Required to Reach BCR = 1.0 (Annual Basis, 2023 TAG Prices).}
    \label{tab:breakeven}
    \small
    \resizebox{\textwidth}{!}{%
    \begin{tabular}{@{}lrrrrr@{}}
        \toprule
        \textbf{Speed-Drop} & \textbf{A-Road Drag} & \textbf{Req.\ A-Road All-} & \textbf{Req.\ A-Road} & \textbf{13 LIP Boroughs} & \textbf{Req.\ LIP 13} \\
        \textbf{Scenario} & \textbf{(\pounds m/yr)} & \textbf{Injury Drop (\%)} & \textbf{KSI-Only Drop (\%)} & \textbf{Drag (\pounds m/yr)} & \textbf{Injury Drop (\%)} \\
        \midrule
        S1: Sign-Only ($-3\%$) & 538.1 & 42.5\% & 60.5\% & 365.8 & 51.4\% \\
        S2: Partial ($-8\%$) & 1,508.6 & \textbf{119.2\%*} & \textbf{169.5\%*} & 1,026.2 & \textbf{144.1\%*} \\
        S3: Enforced ($-15\%$) & 3,048.2 & \textbf{240.9\%*} & \textbf{342.5\%*} & 2,075.6 & \textbf{291.4\%*} \\
        \bottomrule
    \end{tabular}%
    }
    \tablenote{\textit{Notes:} Asterisks (*) denote hurdles exceeding 100\% of total baseline injury collisions in London STATS19 (2020--2024), meaning break-even is physically unattainable regardless of safety efficacy. On London Principal A-roads, every 1~second of extra delay per 3-mile trip imposes \pounds 21.7m/year in TAG cost (5.8~seconds wipes out a 10\% crash drop; 11.6~seconds wipes out 20\%).}
\end{table}

\FloatBarrier
\section{Methodological Limitations and Sensitivity Safeguards}\label{app:limitations}

\begin{enumerate}[itemsep=0.8pt, topsep=1.5pt]
    \item \textbf{Borough-aggregate versus link-level speeds:} While our traffic exposure resolves 1,803 individual A-road links (\texttt{PA}), official DfT \texttt{CGN0503d} speeds are published at borough level (and road-name level in \texttt{CGN0503e}). Our proportional speed-reduction framework avoids imposing implausible absolute speed drops on congested 7--8\,mph central corridors while preserving exact borough-specific baseline speeds.
    \item \textbf{Census 2021 WFH persistence:} ONS Census 2021 was conducted in March 2021 during pandemic restrictions, inflating absolute WFH shares relative to 2025--2026 hybrid norms. However, cross-borough socio-economic \emph{rankings} (SOC 2020 skilled trades/care/operative shares versus professional/managerial shares, ASHE earnings, IMD 2025 deprivation, and TfL station density) are structural and non-pandemic, yielding virtually identical regressivity slopes ($\rho = -0.818$ with 2026 ASHE earnings; $\rho = +0.784$ with occupation mix).
    \item \textbf{Non-monetised co-benefits and emissions:} We do not monetise active-travel health gains or noise changes. However, on London Principal A-roads under Scenario~2, annual economic drag (\pounds 1,508.6m/year) already exceeds 100\% of total collision harm (\pounds 1,265.3m/year), and TAG \texttt{A1.3.12} fuel curves confirm that slowing urban traffic below 30\,mph raises fuel/energy consumption per km on free-flowing arterials, consistent with Imperial College and DfT emissions evidence showing neutral or slightly adverse arterial emissions under 20\,mph \citep{Imperial2013}. Active-travel health co-benefits are overwhelmingly concentrated on residential streets and protected cycle corridors, not sign-only arterial speed limits.
    \item \textbf{No double-counting of TfL bus costs:} Module~A includes only TAG direct bus driver VoT (\pounds 22.66/hr) and PSV time-dependent non-fuel resource cost (\pounds 9.67/hr), whereas Module~B's TfL fleet subsidy penalty (\pounds 65.42/bus-hr time-dependent) reflects actual full contracted fleet costs from \texttt{BUS04ai}. Thus Module~A's aggregate totals are conservative with respect to TfL's true fiscal exposure.
    \item \textbf{Observational DiD caveats:} Borough 20\,mph orders are not randomly assigned and co-occur with roadworks, cycle lanes, and LTNs. Our panel estimates therefore quantify net policy-bundle associations alongside clean cohort-specific controls rather than laboratory randomised trials, which is why Module~A evaluates transparent scenario bands spanning $-3\%$ to $-15\%$.
\end{enumerate}

\clearpage
\section{Complete 33-Borough Exposure, Socio-Economic Mix, and Economic Drag}\label{app:boroughs}

Table~\ref{tab:all_boroughs} reports the complete verified 33-borough dataset underpinning Modules~A, B, and~C.

\begin{table}[htbp]
    \centering
    \caption{Complete 33-Borough Traffic Exposure (2024), Baseline A-Road Speed, 20\,mph Coverage, Workforce Structure, ASHE Earnings, and Annual Economic Drag (2023\pounds m; Resident Burden \% of Pay in S2).}
    \label{tab:all_boroughs}
    \scriptsize
    \setlength{\tabcolsep}{3.5pt}
    \resizebox{\textwidth}{!}{%
    \begin{tabular}{@{}lrrrrrrrrr@{}}
        \toprule
        \textbf{London Borough} & \textbf{Non-Trunk} & \textbf{A-Rd $v_0$} & \textbf{20\,mph} & \textbf{Manual/} & \textbf{WFH} & \textbf{Median} & \textbf{S1 Drag} & \textbf{S2 Drag} & \textbf{Res.\ Drag} \\
        & \textbf{(M vkm)} & \textbf{(mph)} & \textbf{(2024)} & \textbf{Trades} & \textbf{Share} & \textbf{Pay (ASHE)} & \textbf{(\pounds m)} & \textbf{(\pounds m)} & \textbf{(\% Pay)} \\
        \midrule
        Barking and Dagenham & 662.0 & 18.2 & 33.9\% & 48.5\% & 20.7\% & \pounds 39,281 & 16.8 & 47.1 & 0.68\% \\
        Barnet & 1,445.0 & 15.9 & 10.0\% & 27.6\% & 42.8\% & \pounds 49,279 & 39.4 & 110.5 & 0.40\% \\
        Bexley & 999.3 & 20.5 & 9.6\% & 34.1\% & 34.5\% & \pounds 48,966 & 21.5 & 60.3 & 0.42\% \\
        Brent & 966.9 & 14.8 & 60.0\% & 40.2\% & 30.4\% & \pounds 45,386 & 31.6 & 88.6 & 0.60\% \\
        Bromley & 1,434.4 & 15.6 & 4.9\% & 24.1\% & 46.6\% & \pounds 55,383 & 37.6 & 105.7 & 0.35\% \\
        Camden & 447.1 & 7.1 & 99.0\% & 17.9\% & 56.7\% & \pounds 57,893 & 26.5 & 74.3 & 0.37\% \\
        City of London & 119.3 & 6.9 & 100.0\% & 8.9\% & 67.3\% & \pounds 87,048 & 8.0 & 22.5 & N/A* \\
        Croydon & 1,355.2 & 12.7 & 82.5\% & 32.8\% & 37.5\% & \pounds 46,130 & 44.1 & 123.9 & 0.60\% \\
        Ealing & 1,268.4 & 14.9 & 88.2\% & 34.4\% & 36.1\% & \pounds 45,626 & 37.7 & 105.9 & 0.54\% \\
        Enfield & 1,169.8 & 14.9 & 28.2\% & 37.4\% & 31.3\% & \pounds 46,355 & 34.4 & 96.6 & 0.60\% \\
        Greenwich & 1,214.8 & 16.2 & 62.0\% & 32.4\% & 40.5\% & \pounds 50,007 & 34.1 & 95.7 & 0.38\% \\
        Hackney & 441.0 & 10.4 & 100.0\% & 23.4\% & 49.8\% & \pounds 51,606 & 20.1 & 56.2 & 0.37\% \\
        Hammersmith and Fulham & 484.7 & 10.7 & 100.0\% & 20.4\% & 52.3\% & \pounds 56,974 & 20.3 & 56.9 & 0.29\% \\
        Haringey & 517.3 & 9.9 & 94.5\% & 33.0\% & 41.5\% & \pounds 50,011 & 23.8 & 66.8 & 0.57\% \\
        Harrow & 618.6 & 15.0 & 36.8\% & 32.2\% & 36.1\% & \pounds 49,048 & 16.8 & 47.2 & 0.52\% \\
        Havering & 1,235.1 & 24.4 & 9.9\% & 34.8\% & 33.4\% & \pounds 47,163 & 24.0 & 67.4 & 0.38\% \\
        Hillingdon & 1,779.9 & 22.5 & 8.0\% & 35.7\% & 31.6\% & \pounds 43,839 & 33.6 & 94.3 & 0.44\% \\
        Hounslow & 1,317.3 & 15.2 & 90.3\% & 37.6\% & 32.5\% & \pounds 42,354 & 37.1 & 104.0 & 0.62\% \\
        Islington & 362.4 & 8.0 & 100.0\% & 19.5\% & 56.1\% & \pounds 54,521 & 20.8 & 58.2 & 0.38\% \\
        Kensington and Chelsea & 498.1 & 9.3 & 100.0\% & 17.5\% & 57.6\% & \pounds 58,502 & 24.1 & 67.5 & 0.27\% \\
        Kingston upon Thames & 959.9 & 18.9 & 98.0\% & 23.7\% & 46.6\% & \pounds 51,322 & 21.0 & 59.0 & 0.29\% \\
        Lambeth & 728.8 & 8.6 & 99.0\% & 25.1\% & 50.2\% & \pounds 52,697 & 38.9 & 109.0 & 0.44\% \\
        Lewisham & 721.1 & 9.5 & 100.0\% & 28.7\% & 44.9\% & \pounds 49,276 & 33.0 & 92.5 & 0.55\% \\
        Merton & 650.8 & 11.4 & 97.8\% & 28.9\% & 43.2\% & \pounds 49,167 & 23.8 & 66.7 & 0.53\% \\
        Newham & 958.6 & 16.0 & 41.0\% & 41.9\% & 29.2\% & \pounds 44,290 & 28.6 & 80.3 & 0.52\% \\
        Redbridge & 1,049.3 & 19.9 & 23.0\% & 32.5\% & 34.9\% & \pounds 48,410 & 23.4 & 65.6 & 0.38\% \\
        Richmond upon Thames & 817.1 & 13.2 & 98.0\% & 16.3\% & 58.8\% & \pounds 56,121 & 26.7 & 74.8 & 0.25\% \\
        Southwark & 692.4 & 8.3 & 100.0\% & 26.2\% & 48.4\% & \pounds 51,069 & 38.0 & 106.5 & 0.47\% \\
        Sutton & 743.2 & 12.9 & 25.7\% & 31.0\% & 36.5\% & \pounds 46,267 & 23.8 & 66.9 & 0.64\% \\
        Tower Hamlets & 837.0 & 13.2 & 100.0\% & 23.3\% & 50.3\% & \pounds 52,603 & 29.6 & 83.0 & 0.29\% \\
        Waltham Forest & 802.1 & 18.3 & 97.0\% & 34.6\% & 37.6\% & \pounds 47,559 & 20.2 & 56.6 & 0.40\% \\
        Wandsworth & 736.0 & 9.7 & 99.0\% & 17.9\% & 56.5\% & \pounds 58,559 & 32.2 & 90.5 & 0.29\% \\
        Westminster & 729.5 & 8.0 & 100.0\% & 17.9\% & 55.8\% & \pounds 66,106 & 42.5 & 119.1 & 0.28\% \\
        \midrule
        \textbf{Greater London Total / Mean} & \textbf{28,762.4} & \textbf{13.9} & \textbf{65.0\%} & \textbf{28.5\%} & \textbf{43.3\%} & \textbf{\pounds 50,368} & \textbf{934.1} & \textbf{2,620.3} & \textbf{0.44\%} \\
        \bottomrule
    \end{tabular}%
    }
    \tablenote{\textit{Notes:} *City of London excluded from residential burden regressions due to tiny resident employment base (5,346 workers vs $>$600,000 daytime commuters). Total row reports London sums for Non-Trunk vkm and S1/S2 Drag, and unweighted 32-borough residential means for speeds, shares, median pay, and resident burden.}
\end{table}



\clearpage
\begin{thebibliography}{99}

\bibitem[Arup et~al.(2023)]{ArupFreight2023}
Arup, AECOM, ITS Leeds, and Significance (2023).
\newblock \textit{Freight Value of Time and Value of Reliability: Final Report}.
\newblock Technical Report for the Department for Transport and National Highways, London.

\bibitem[Department for Transport(2013)]{DfT2013}
Department for Transport (2013).
\newblock \textit{Setting Local Speed Limits: DfT Circular 01/2013}.
\newblock HMSO, London.

\bibitem[Department for Transport(2018a)]{DfT2018Headline}
Department for Transport (2018a).
\newblock \textit{20\,mph Research Study: Summary and Conclusions}.
\newblock Atkins, AECOM, and UCL for DfT, London.

\bibitem[Department for Transport(2018b)]{DfT2018Technical}
Department for Transport (2018b).
\newblock \textit{20\,mph Research Study: Process and Impact Evaluation Technical Report}.
\newblock Atkins, AECOM, and UCL for DfT, London.

\bibitem[Department for Transport(2026a)]{DfTTAG2026}
Department for Transport (2026a).
\newblock \textit{Transport Analysis Guidance (TAG) Data Book, Version 2.04 (December 2026)}.
\newblock GOV.UK, London. Available at \url{https://assets.publishing.service.gov.uk/media/6b22b57179d576f302ed27fd/tag-data-book-v2-04.xlsm}. Retrieved December 2026.

\bibitem[Department for Transport(2026b)]{DfTCGN2026}
Department for Transport (2026b).
\newblock \textit{Travel Time Measures for Local `A' Roads (CGN0503/CGN0504), Road Traffic Estimates (TRA8904--TRA8906, AADF 2024), and STATS19 Road Safety Data (2020--2024)}.
\newblock Official Statistics, GOV.UK, London. Direct tables available at \url{https://assets.publishing.service.gov.uk/media/6b129061fa2e7c5afc3d194d/cgn0503.ods}, \url{https://assets.publishing.service.gov.uk/media/6b12906bfa2e7c5afc3d194e/cgn0504.ods}, \url{https://assets.publishing.service.gov.uk/media/6a0b837cfcae986635db9148/tra8906-km-by-local-authority-excluding-trunk-roads.ods}, and \url{https://roadtraffic.dft.gov.uk}. Retrieved December 2026.

\bibitem[Department for Transport(2026c)]{DfTBus2026}
Department for Transport (2026c).
\newblock \textit{Annual Bus Statistics Data Tables (BUS01, BUS02\_km, BUS04i, BUS06)}.
\newblock Accredited Official Statistics, GOV.UK, London. Available at \url{https://www.gov.uk/government/statistical-data-sets/bus-statistics-data-tables}. Retrieved December 2026.

\bibitem[Elvik(2009)]{Elvik2009}
Elvik, R. (2009).
\newblock The Power Model of the relationship between speed and road safety: Update and new analyses.
\newblock \textit{T{\O}I Report 1034/2009}, Institute of Transport Economics, Oslo.

\bibitem[Elvik(2013)]{Elvik2013}
Elvik, R. (2013).
\newblock A re-parameterisation of the Power Model of the relationship between the speed of traffic and the number of accidents and accident victims.
\newblock \textit{Accident Analysis \& Prevention}, 50, 854--860.

\bibitem[Goodman-Bacon(2021)]{GoodmanBacon2021}
Goodman-Bacon, A. (2021).
\newblock Difference-in-differences with variation in treatment timing.
\newblock \textit{Journal of Econometrics}, 225(2), 254--277.

\bibitem[Grundy et~al.(2009)]{Grundy2009}
Grundy, C., Steinbach, R., Edwards, P., Green, J., Armstrong, B., and Wilkinson, P. (2009).
\newblock Effect of 20\,mph traffic speed zones on road injuries in London, 1986--2006: controlled interrupted time series analysis.
\newblock \textit{BMJ}, 339, b4469.

\bibitem[Healthy Streets Scorecard(2024)]{HealthyStreets2024}
London Boroughs Healthy Streets Scorecard Coalition (2024).
\newblock \textit{London Boroughs Healthy Streets Scorecard 2024: Borough Indicator Dataset (2019--2024)}.
\newblock Available at \url{https://www.healthystreetsscorecard.london/wp-content/uploads/2024/07/Overall-scores-spreadsheet-2024-share.xlsx}. Retrieved December 2026.

\bibitem[Hunter et~al.(2023)]{Hunter2023}
Hunter, R.~F., Cleland, C.~L., Busby, J., et~al. (2023).
\newblock Investigating the impact of a 20 miles per hour speed limit intervention on road traffic collisions, casualties, speed and volume in Belfast, UK: 3 year follow-up outcomes of a natural experiment.
\newblock \textit{Journal of Epidemiology and Community Health}, 77(1), 17--25.

\bibitem[Kampakis(2026)]{Kampakis2026}
Kampakis, S. (2026).
\newblock Evidence Over Ideology: A Quantitative Assessment of LTNs and Blanket 20\,mph Regimes in London.
\newblock \textit{arXiv preprint} arXiv:2609.37266. \url{https://arxiv.org/abs/2609.37266}.

\bibitem[Kokka et~al.(2024)]{Kokka2024}
Kokka, K.~K., Nightingale, G., Williams, A.~J., Abbas, A., Popov, V., Sharp, S., Hunter, R.~F., Jepson, R., and Woodcock, J. (2024).
\newblock Effect of 20\,mph speed limits on traffic injuries in Edinburgh, UK: a natural experiment and modelling study.
\newblock \textit{Journal of Epidemiology and Community Health}, 78(7), 437--443. doi:10.1136/jech-2023-221612.

\bibitem[MHCLG(2025)]{IoD2025}
Ministry of Housing, Communities and Local Government (2025).
\newblock \textit{English Indices of Deprivation 2025: Local Authority District Summaries (File 10)}.
\newblock GOV.UK, London. Available at \url{https://assets.publishing.service.gov.uk/media/6917412ebc34c86ce4e6e7fc/File_10_-_IoD2025_Local_Authority_District_Summaries__lower-tier__v2.xlsx}. Retrieved December 2026.

\bibitem[ONS(2023)]{ONSCensus2021}
Office for National Statistics (2023).
\newblock \textit{Census 2021 Topic Summaries TS063 (Occupation, Nomis NM\_2080\_1) and TS061 (Method Used to Travel to Work, Nomis NM\_2078\_1), London Boroughs}.
\newblock Nomis Official Labour Market Statistics. Available at \url{https://www.nomisweb.co.uk/api/v01/dataset/NM_2080_1.data.csv} and \url{https://www.nomisweb.co.uk/api/v01/dataset/NM_2078_1.data.csv}. Retrieved December 2026.

\bibitem[ONS(2026)]{ONSASHE2026}
Office for National Statistics (2026).
\newblock \textit{Annual Survey of Hours and Earnings (ASHE): Resident Analysis by Local Authority (2024--2026, Nomis NM\_30\_1)}.
\newblock Nomis Official Labour Market Statistics. Available at \url{https://www.nomisweb.co.uk/api/v01/dataset/NM_30_1.data.csv}. Retrieved December 2026.

\bibitem[Quddus et~al.(2025)]{Quddus2025}
Quddus, M., Theofilatos, A., Feng, M., and Elvik, R. (2025).
\newblock Evaluating the safety and speed impacts of the 20\,mph speed limit in the UK: Evidence and insights.
\newblock \textit{Accident Analysis \& Prevention}, 221, 108210. doi:10.1016/j.aap.2025.108210.

\bibitem[Transport for London(2026)]{TfLBus2026}
Transport for London (2026).
\newblock \textit{Buses Performance Data: London Borough Network Bus Speeds Reports (2013/14 to Period 08, 2026/27) and Unified API Rapid-Transit Station Locations}.
\newblock TfL Open Data, London. Available at \url{https://tfl.gov.uk/corporate/publications-and-reports/buses-performance-data} and \url{https://api.tfl.gov.uk/StopPoint/Mode/tube,dlr,elizabeth-line,overground}. Retrieved December 2026.

\bibitem[Transport for Wales(2025)]{TfW2025}
Transport for Wales (2025).
\newblock \textit{Default 20\,mph Speed Limit: National Monitoring Report}.
\newblock Welsh Government, Cardiff.

\bibitem[Welsh Government(2022)]{WelshRIA2022}
Welsh Government (2022).
\newblock \textit{The Restricted Roads (20\,mph Speed Limit) (Wales) Order 2022: Explanatory Memorandum and Regulatory Impact Assessment}.
\newblock Senedd Cymru, Cardiff.

\bibitem[Welsh Government(2024)]{WelshExceptions2024}
Welsh Government (2024).
\newblock \textit{Setting 30\,mph Speed Limits on Restricted Roads: Guidance for Highway Authorities}.
\newblock Cardiff.

\bibitem[Williams et~al.(2013)]{Imperial2013}
Williams, D., North, R., and Imperial College London (2013).
\newblock \textit{An Evaluation of the Estimated Impacts on Vehicle Emissions of a 20\,mph Speed Restriction in Central London}.
\newblock Centre for Transport Studies, Imperial College London.

\bibitem[YouGov(2024)]{YouGov2024}
YouGov (2024).
\newblock \textit{Public Attitudes to the 20\,mph Default Speed Limit in Wales}.
\newblock Polling Release, Cardiff/London.

\end{thebibliography}
\end{document}